\pdfoutput=1

\documentclass[manuscript,nonacm]{acmart}

\AtBeginDocument{%
  \providecommand\BibTeX{{%
    \normalfont B\kern-0.5em{\scshape i\kern-0.25em b}\kern-0.8em\TeX}}}
\newcommand{\pquote}[2]{%
  \begin{quote}\emph{``#1''}\hfill---~\textit{#2}\end{quote}}
\newcommand{\pq}[2]{\emph{``#1''}~(\textit{#2})}

\newif\ifrevmarks \revmarksfalse

\usepackage[utf8]{inputenc}
\usepackage{booktabs}
\usepackage{tikz}
\usepackage{wrapfig}
\usepackage{multirow}
\usepackage{makecell}
\usepackage{enumitem}
\usepackage{csquotes}
\usepackage[para]{footmisc}

\usepackage{titlesec}

\titleformat{\paragraph}[runin]{\normalfont\fontseries{b}\selectfont}{\theparagraph}{1em}{}

\setcopyright{none}
\copyrightyear{2027}
\acmYear{2027}
\acmDOI{XXXXXXX.XXXXXXX}

\acmConference[CHI '27]{CHI Conference on Human Factors in Computing Systems}{May 10--14, 2027}{Pittsburgh, PA, USA}
\acmBooktitle{Proceedings of the 2027 CHI Conference on Human Factors in Computing Systems (CHI '27), May 10--14, 2027, Pittsburgh, PA, USA}

\begin{document}

\title[``I Think We Did This'']{``I Think We Did This'': Erosion and Reassertion of Students' Design Intention in AI-Saturated Work}

\author{Hauke Sandhaus}
\orcid{0000-0002-4169-0197}
\affiliation{%
  \institution{Cornell Tech}
  \city{New York}
  \state{NY}
  \country{USA}}
\email{hgs52@cornell.edu}

\author{Ruixiang Han}
\orcid{0000-0002-8518-566X}
\affiliation{%
  \institution{Cornell Tech}
  \city{New York}
  \state{NY}
  \country{USA}}
\email{rh652@cornell.edu}

\author{Maria Teresa Parreira}
\orcid{0000-0001-6191-3127}
\affiliation{%
  \institution{Cornell Tech}
  \city{New York}
  \state{NY}
  \country{USA}}
\email{mb2554@cornell.edu}

\author{Wendy Ju}
\orcid{0000-0002-3119-611X}
\affiliation{%
  \institution{Cornell Tech}
  \city{New York}
  \state{NY}
  \country{USA}}
\email{wendyju@cornell.edu}

\renewcommand{\shortauthors}{Sandhaus et al.}

\begin{abstract}

In open-ended design courses, a student's design intent is critical; without it, almost any design could be justified. AI now takes part in every stage of design, and intent can be lost. We conducted artifact walk-through interviews with eighteen master's students in interactive device design. Intent eroded along two paths. The tool afforded some directions so readily that they became the design. The design record also eroded: shared accounts, assistant memory, and merged teammate contributions obscured who contributed what, and students generated records retrospectively, leaving them unsure what they had done and why. Students pushed back in two ways. Design intent cosmetics, such as sketches and diagrams made after the fact, restored the feeling of authorship but not the intent. Design intent recapture repaired generated artifacts, steered the AI with rules, or kept it out. Intent survived best when students knew early what they wanted and stayed committed. %
 \end{abstract}



\begin{teaserfigure}
\centering
\resizebox{\textwidth}{!}{%
\begin{tikzpicture}[x=1cm,y=1cm, lab/.style={font=\large, align=center, anchor=north}, arr/.style={font=\large, align=center}]
  \node[anchor=south west, inner sep=0] (a1) at (0,0) {\includegraphics[height=3.4cm]{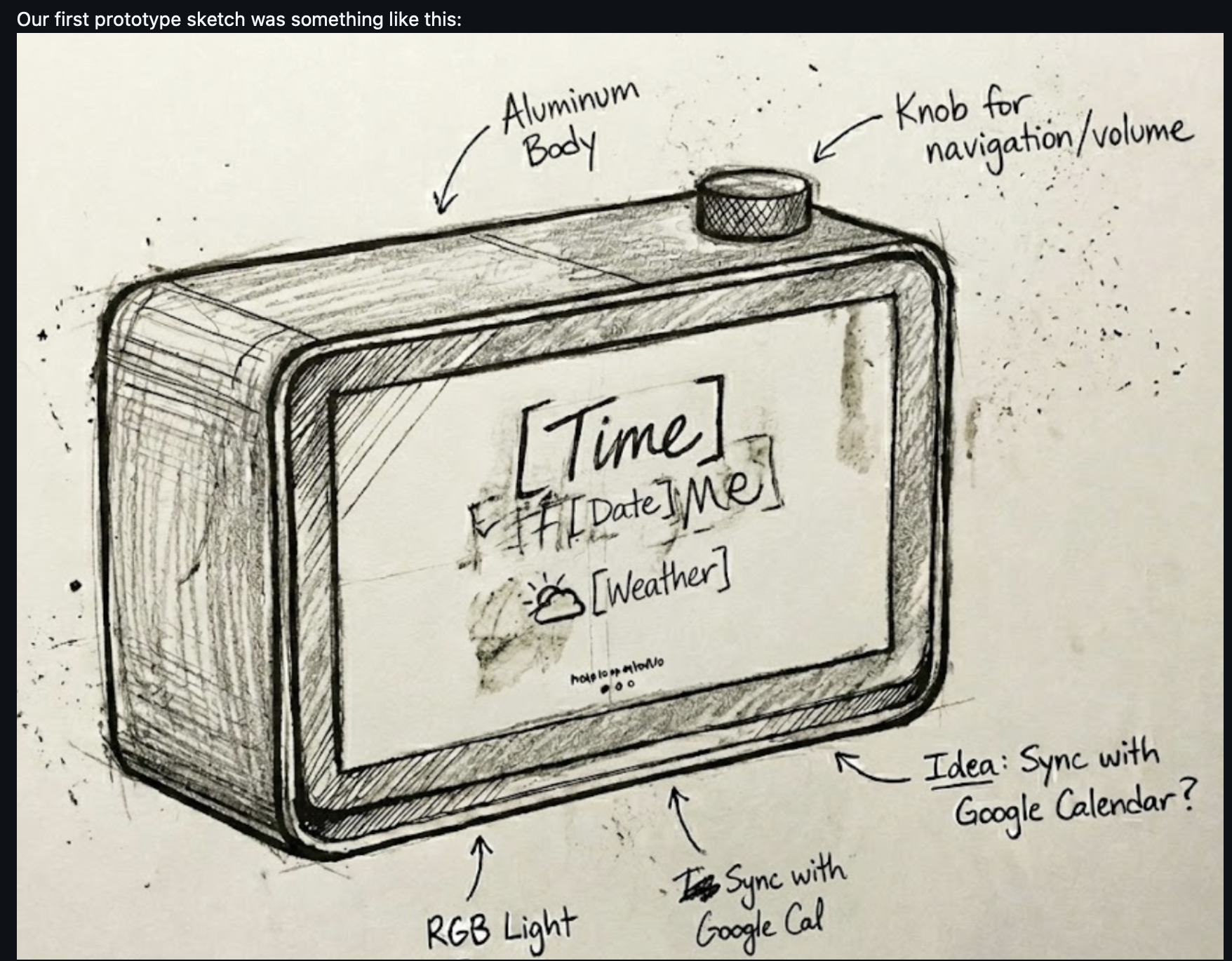}};
  \node[anchor=south west, inner sep=0] (a2) at (4.55,0) {\includegraphics[height=3.4cm]{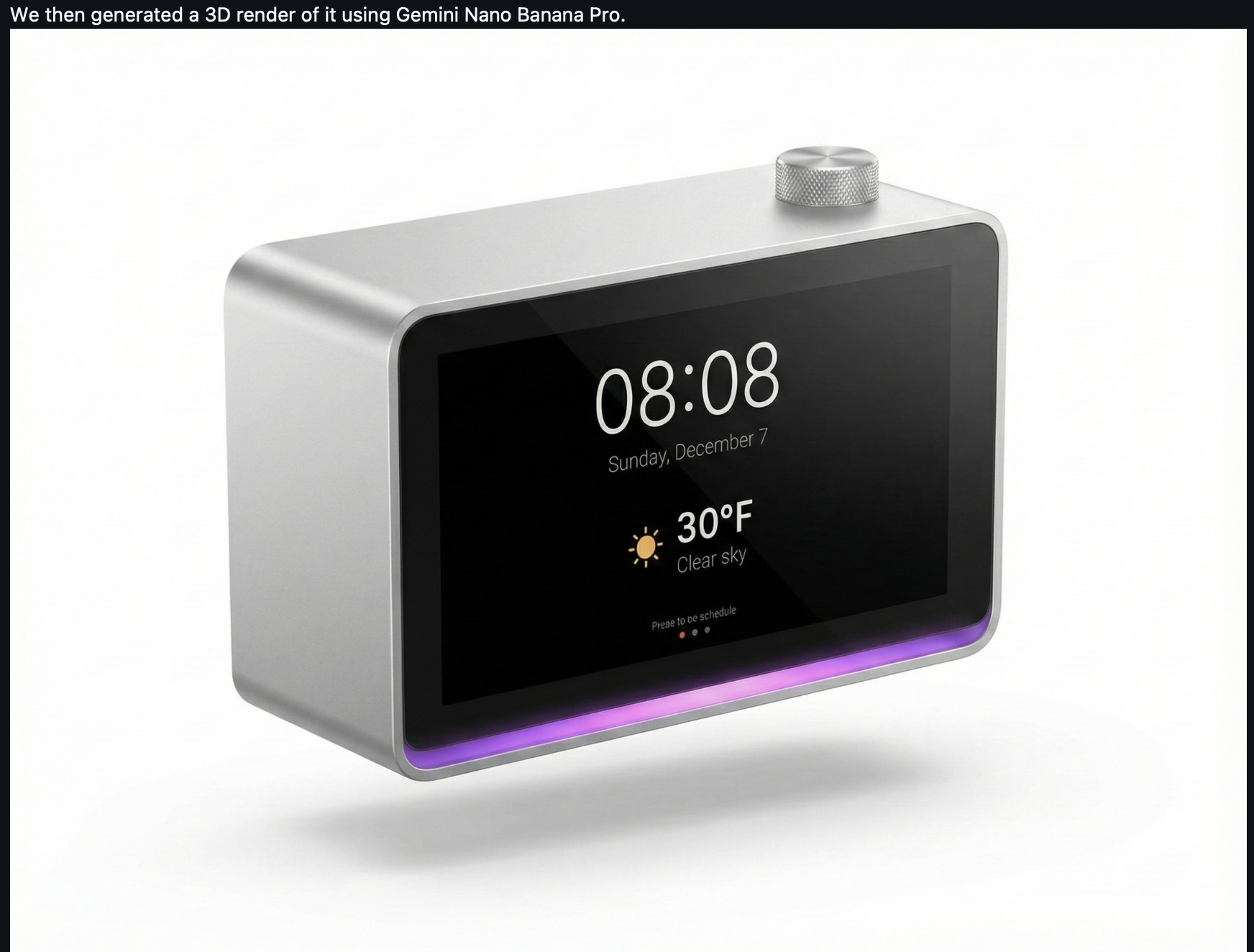}};
  \node[anchor=south west, inner sep=0] (a3) at (9.5,0) {\includegraphics[height=3.4cm]{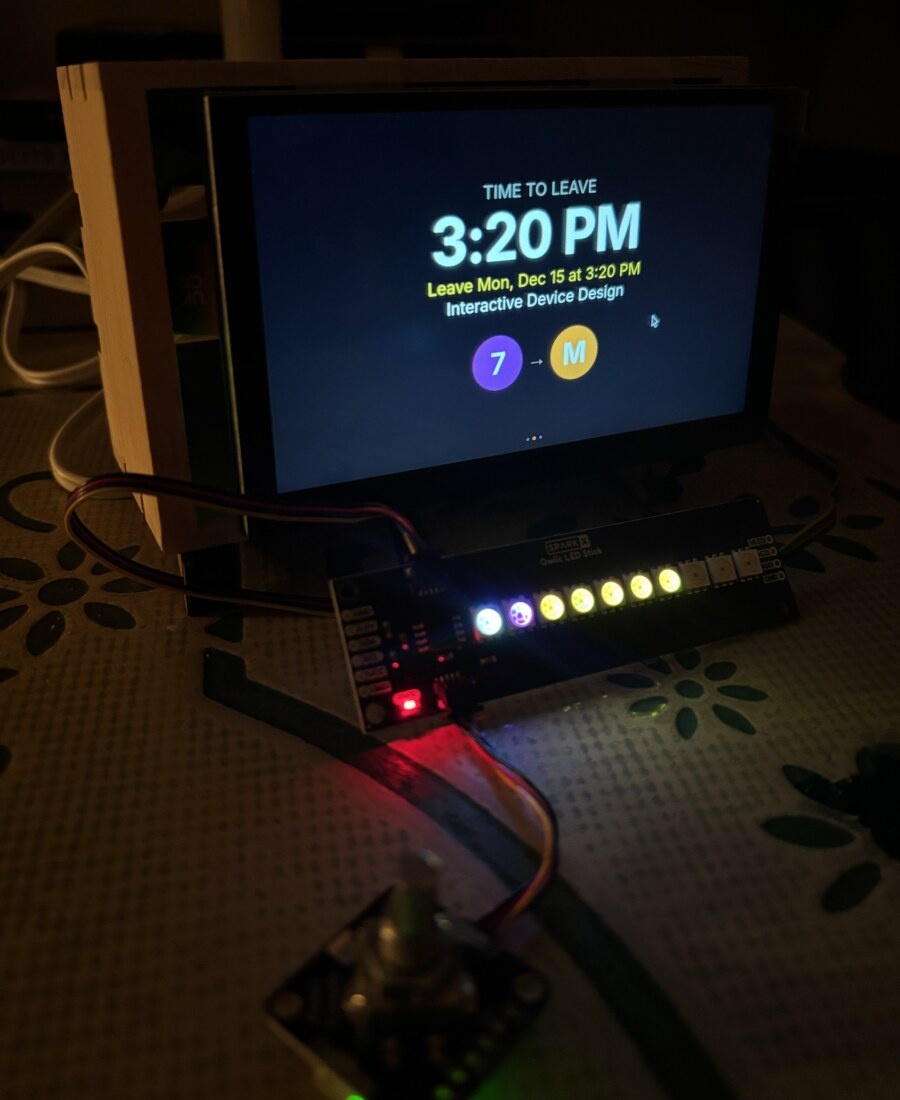}};
  \node[anchor=south west, inner sep=0] (b1) at (12.75,0) {\includegraphics[height=3.4cm]{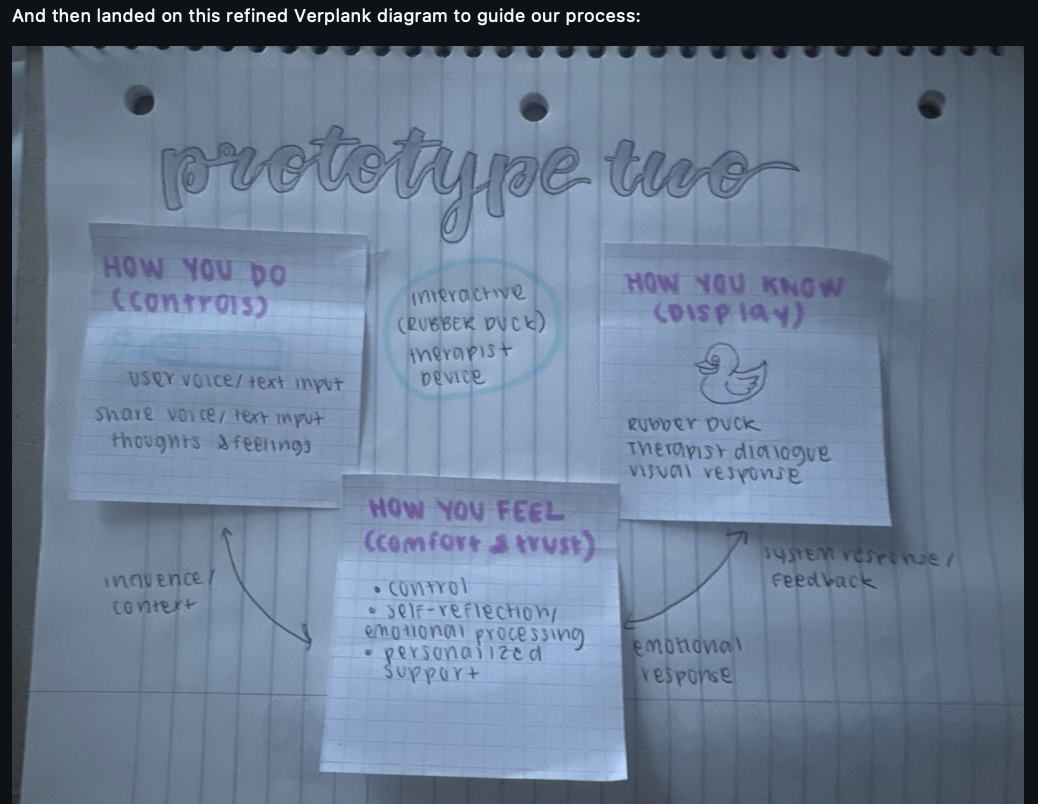}};
  \node[anchor=south west, inner sep=0] (b2) at (17.35,0) {\includegraphics[height=3.4cm]{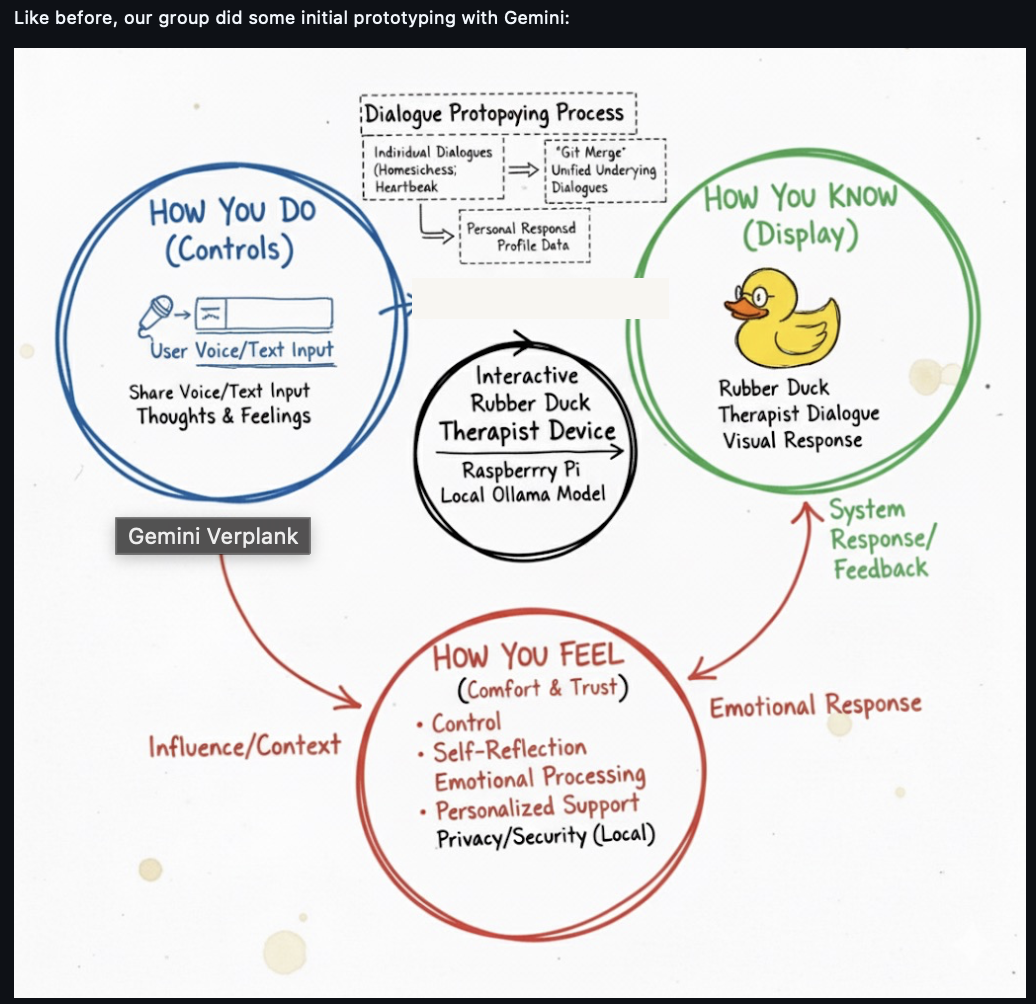}};
  \node[lab, text width=4.3cm] at (2.2,-0.1) {(a.1) ``first prototype sketch''}; \node[lab, text width=4.6cm] at (6.8,-0.1) {(a.2) render}; \node[lab, text width=3.1cm] at (10.9,-0.1) {(a.3) the device};
  \node[lab, text width=4.4cm] at (14.95,-0.1) {(b.1) diagram drawn by hand}; \node[lab, text width=3.6cm] at (19.1,-0.1) {(b.2) generated diagram};
  \draw[->, thick] (0.2,3.75) -- (12.2,3.75) node[pos=0.5, above, arr, text width=11.8cm] {documented order: sketch, then render, then the device};
  \draw[<-, thick, red!70!black] (0.2,-1.2) -- (12.2,-1.2) node[pos=0.5, below, arr, text width=11.8cm, text=red!70!black] {actual order: the device was built, then the render and the ``sketch'' were generated};
  \draw[->, thick] (12.85,3.75) -- (20.9,3.75) node[pos=0.5, above, arr, text width=7.9cm] {documented order:\\ hand-drawn diagram guides the build};
  \draw[<-, thick, red!70!black] (12.85,-1.2) -- (20.9,-1.2) node[pos=0.5, below, arr, text width=7.9cm, text=red!70!black] {actual order: diagram generated, then redrawn by hand one to one (\emph{design intent cosmetics})};
\end{tikzpicture}}
\caption{Examples of post-facto generation of design artifacts in design documentation from the interactive device design course. (a) Alarm clock documented as sketch → render → device (black), but both images were generated from built artifact (red). (b) A hand-drawn state diagram copied from a generated one.}
\Description{Five panels from student course repositories, in two groups: three from one team on the left and two from another team on the right. A pencil-style sketch of an alarm clock with annotations; a photorealistic render of the same device; a photograph of the built device, a small screen reading time to leave beside a strip of lights and a knob; a photograph of an interaction diagram drawn by hand on lined paper with sticky notes; the Gemini-generated interaction diagram with colored circles that it was copied from. Above each group a black arrow points left to right and is labeled with the order the documentation presents. Below each group a red arrow points right to left and is labeled with the order in which the work was done. In the interview with P11 the order turned out to be reversed. The device was built first, and both the render and the sketch were generated afterwards. P15's team redrew the generated diagram by hand, one to one, after the fact, which restores the feeling of authorship while the design stays the AI's. Names redacted.}
\label{fig:teaser}
\end{teaserfigure}
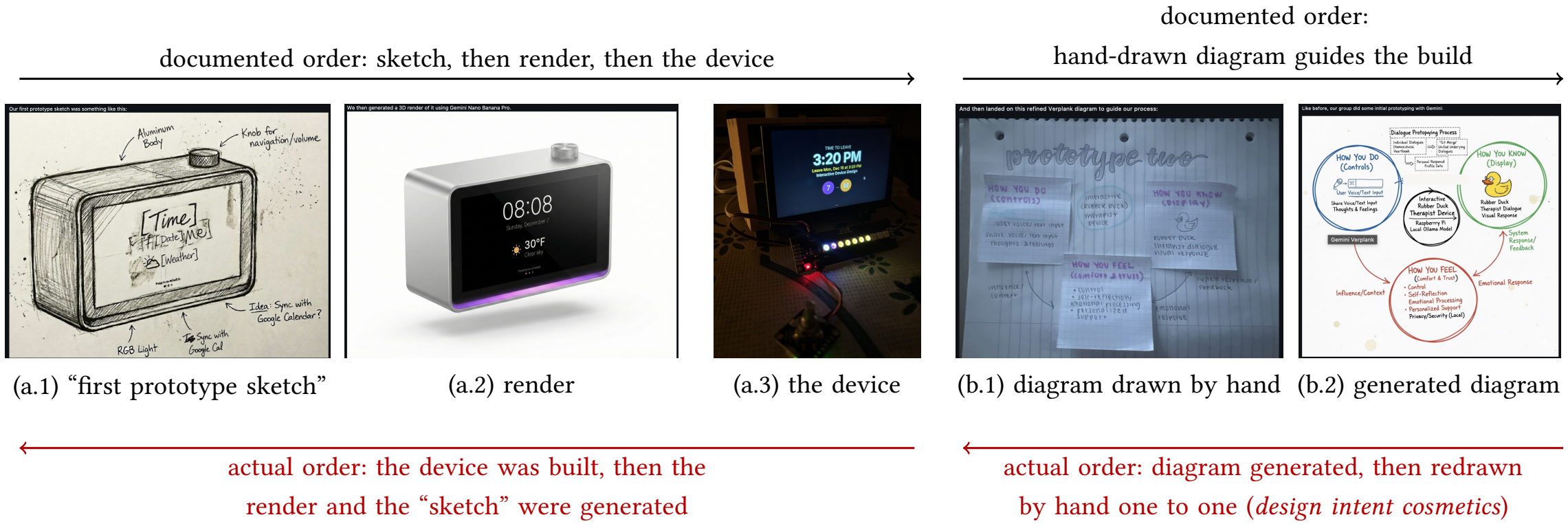
 \maketitle

\section{Introduction}
\label{sec:intro}

What are the ways that AI (sometimes termed LLMs, generative AI, ``models'' or ``algorithms'') is changing design? We can gain some insights by studying students in a classroom setting. The structured format and schedule help to constrain what might be wildly incomparable design activities, the parallel processes of different students help us compare processes, and the repeating nature of courses can help us benchmark changes. Our study is motivated by our subjective concern about the way students are using AI; we ourselves are learning alongside our students what it can do and figuring out what guidance to give them.

In this paper, we study a master's-level project course in interactive device design that has run at our institution for eight years. The course consists of six two-week labs followed by a team final project. In the labs and the final project, students are given a lot of latitude. They choose their team size and their teammates, or work alone, adapt the designs in open-ended ways, and, most importantly for this paper, decide whether and how to use AI in their work. We conducted post-course artifact walk-through interviews with eighteen students from the course, and examined the GitHub repositories that held their lab and final project documentation.

Our analysis of the data focused on design intent. We define design intent as the designer's goal of their design work. It encompasses the point of view of the design, the alternatives not taken, and the rationale for the direction chosen~\cite{moran2020design}. Its importance in design education has been noted by \citet{schon1983reflective}, \citet{yang2009sketching}, and \citet{oehlberg2009journals}. In an open-ended design course, there is no specification for a target design, so the designers' own intended goals are the benchmark for the design outcome; without intent, almost any outcome could be justified. Because AI has been well documented to steer people toward clich\'{e}s in writing~\cite{doshi2024homogenization, anderson2024homogenization, agarwal2025homogenize} and in image generation~\cite{wadinambiarachchi2024fixation, zhou2024genaiart}, its influence on design intent is deeply concerning. Our research questions were therefore the following.

\begin{figure}[t]
\centering
\resizebox{\textwidth}{!}{%
\begin{tikzpicture}[x=1cm,y=1cm, lab/.style={font=\large, align=center, anchor=north},
  ttl/.style={font=\large\scshape, align=center, anchor=south}, img/.style={anchor=south west, inner sep=0, draw=white, line width=1.2pt}]
  \node[img] at (0.6,0.6) {\includegraphics[height=3.2cm]{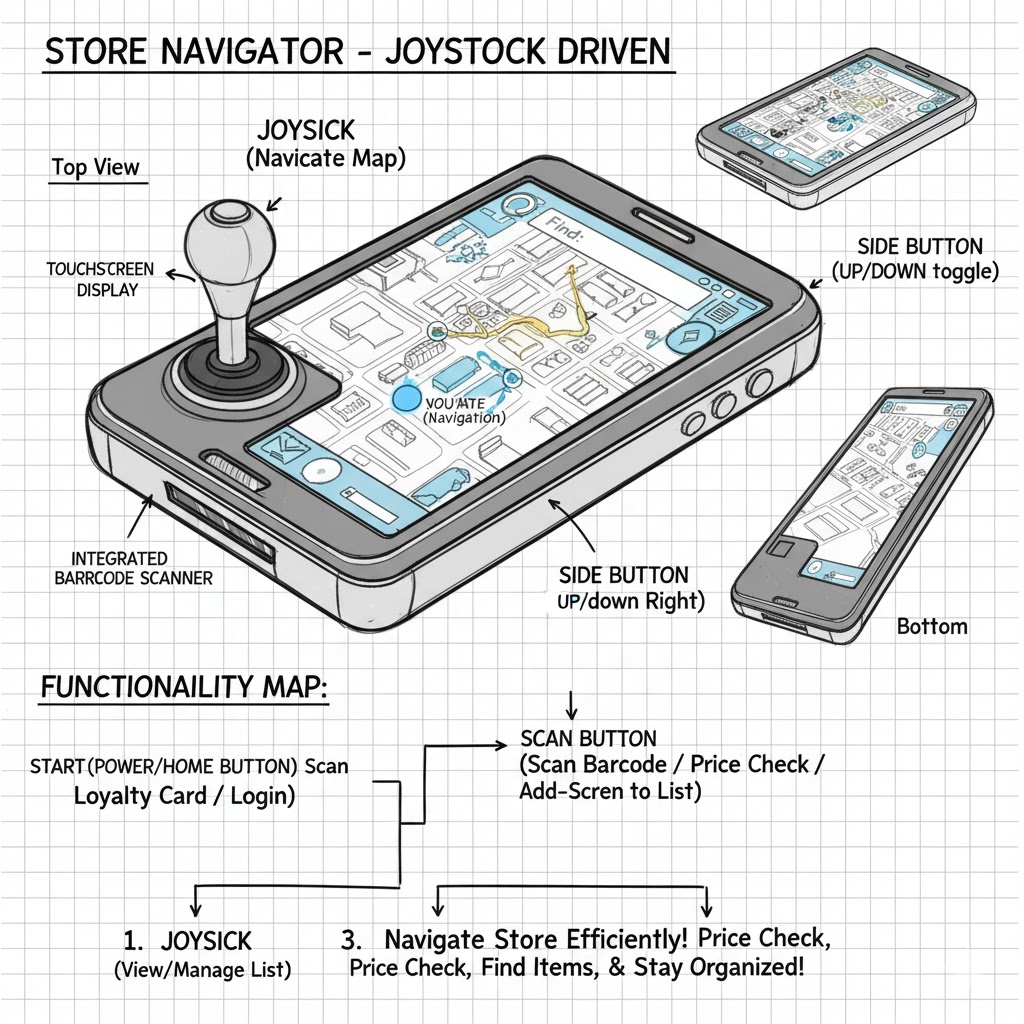}};
  \node[img] at (0.4,0.4) {\includegraphics[height=3.2cm]{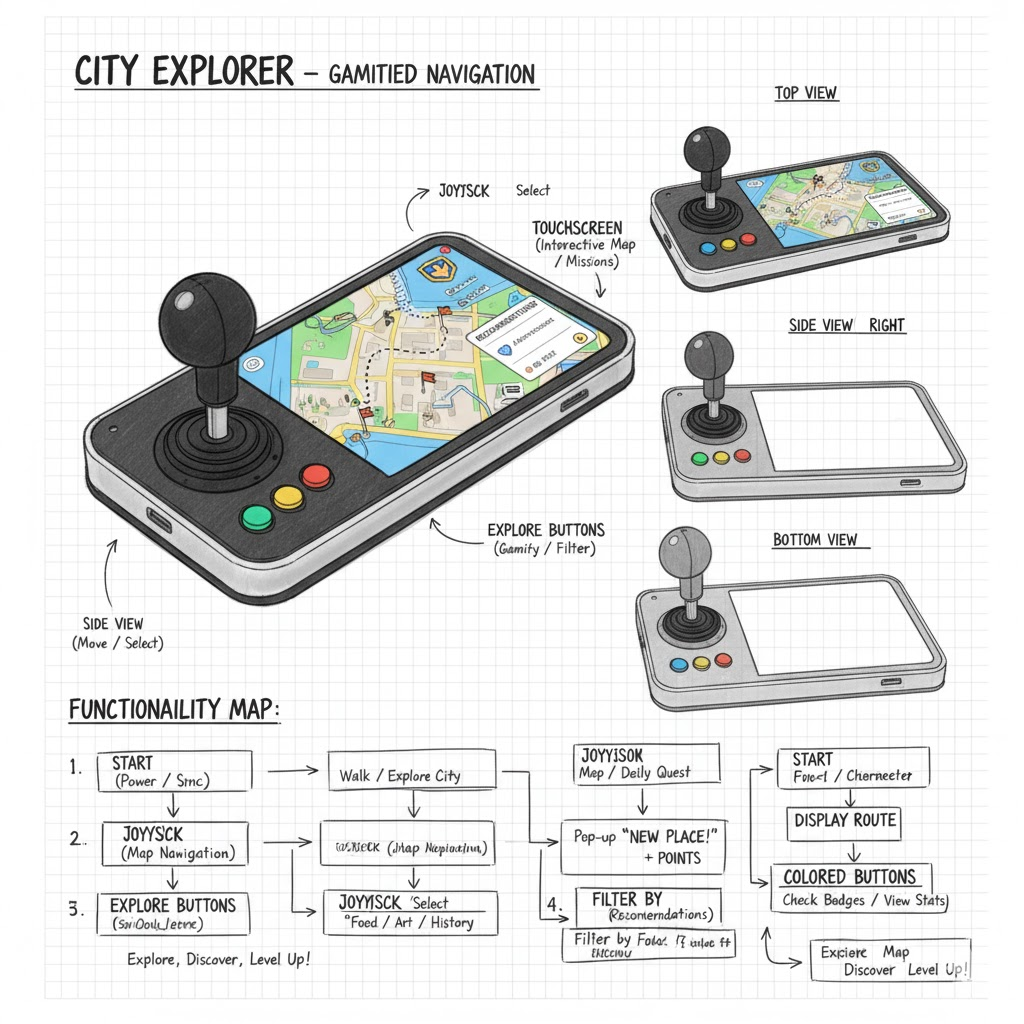}};
  \node[img] at (0.2,0.2) {\includegraphics[height=3.2cm]{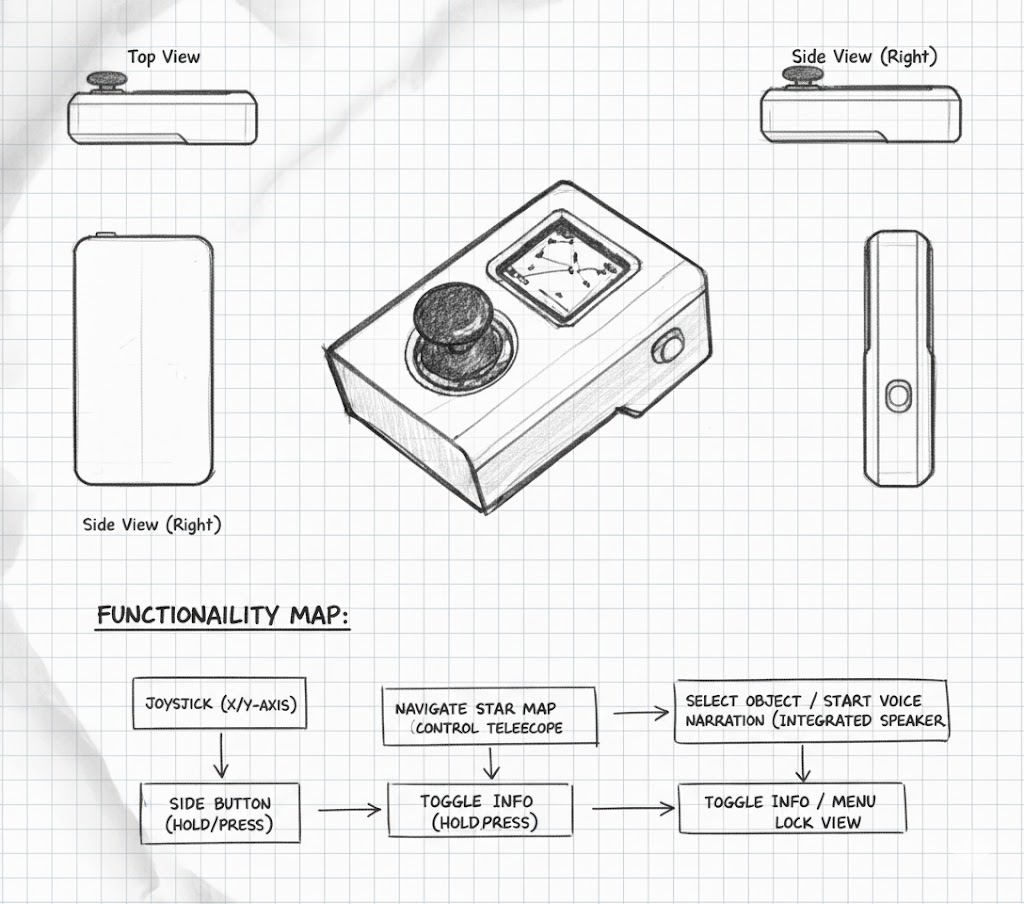}};
  \node[img] (a1) at (0,0) {\includegraphics[height=3.2cm]{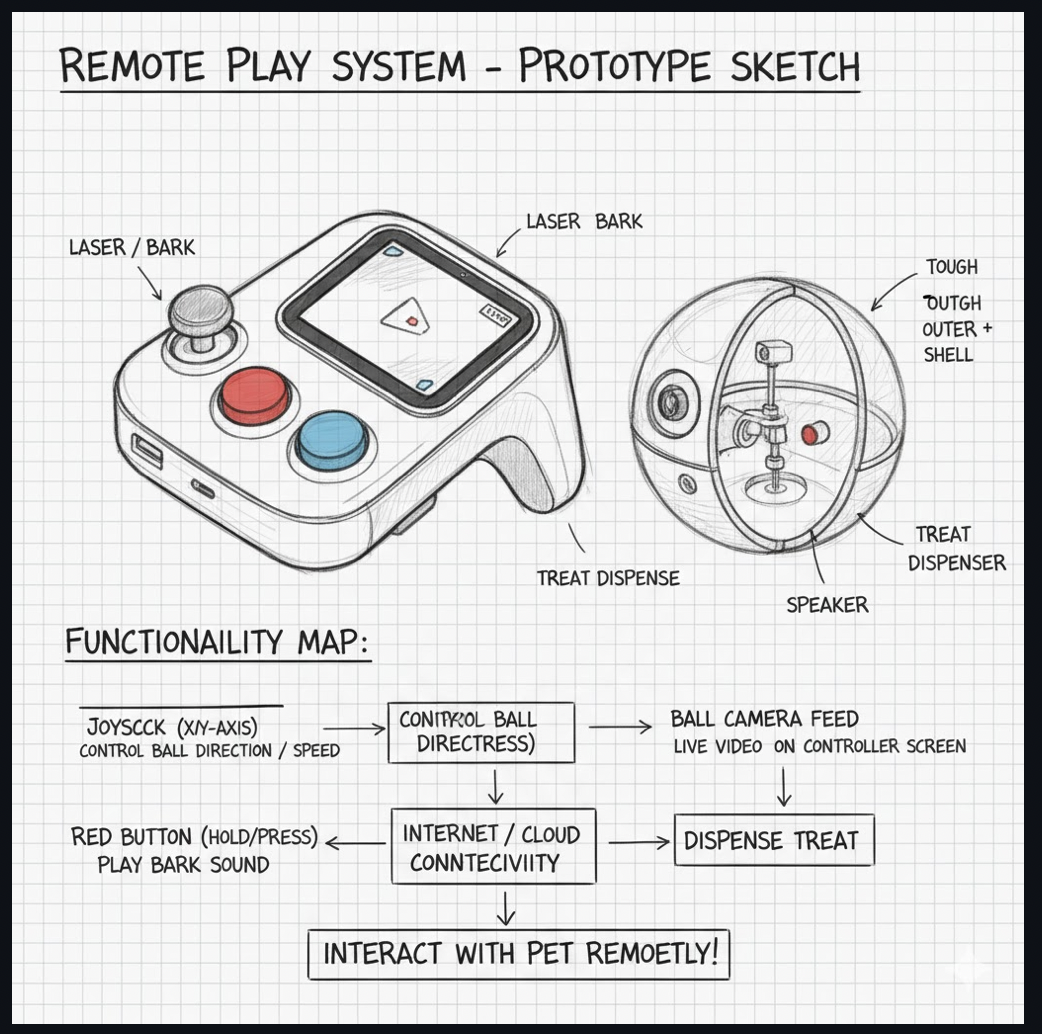}};
  \node[anchor=south west, inner sep=0] (a2) at (4.7,0) {\includegraphics[height=3.2cm]{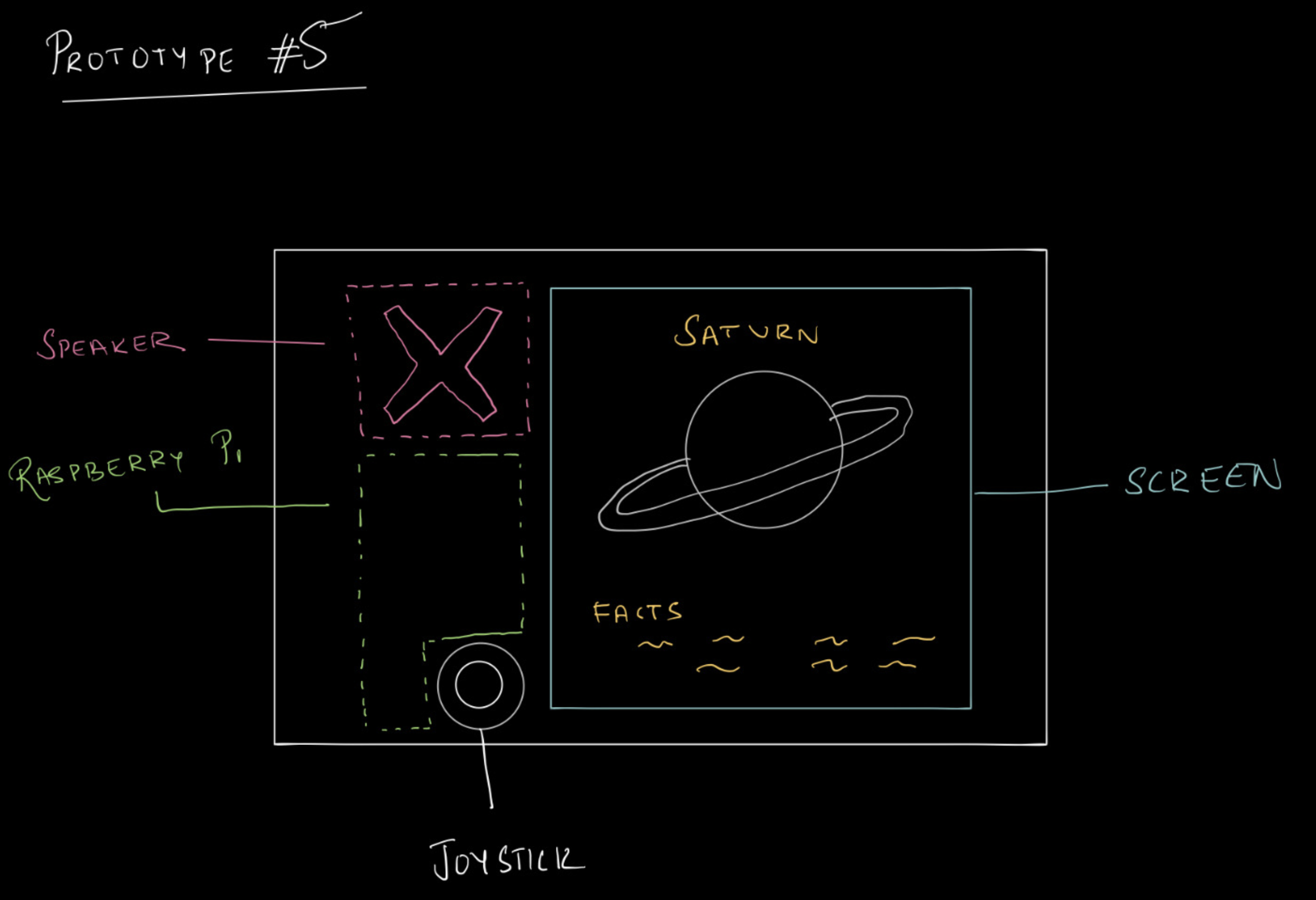}};
  \draw[->, very thick] (3.95,1.6) -- (4.6,1.6);
  \node[ttl] at (4.9,3.9) {(a) repair by redoing};
  \node[lab, text width=3.8cm] at (1.9,-0.1) {(a.1) generated sketches};
  \node[lab, text width=5.2cm] at (7.05,-0.1) {(a.2) drawn by hand, each part named};
  \node[anchor=south west, inner sep=0] (b) at (10.2,0) {\includegraphics[height=3.2cm]{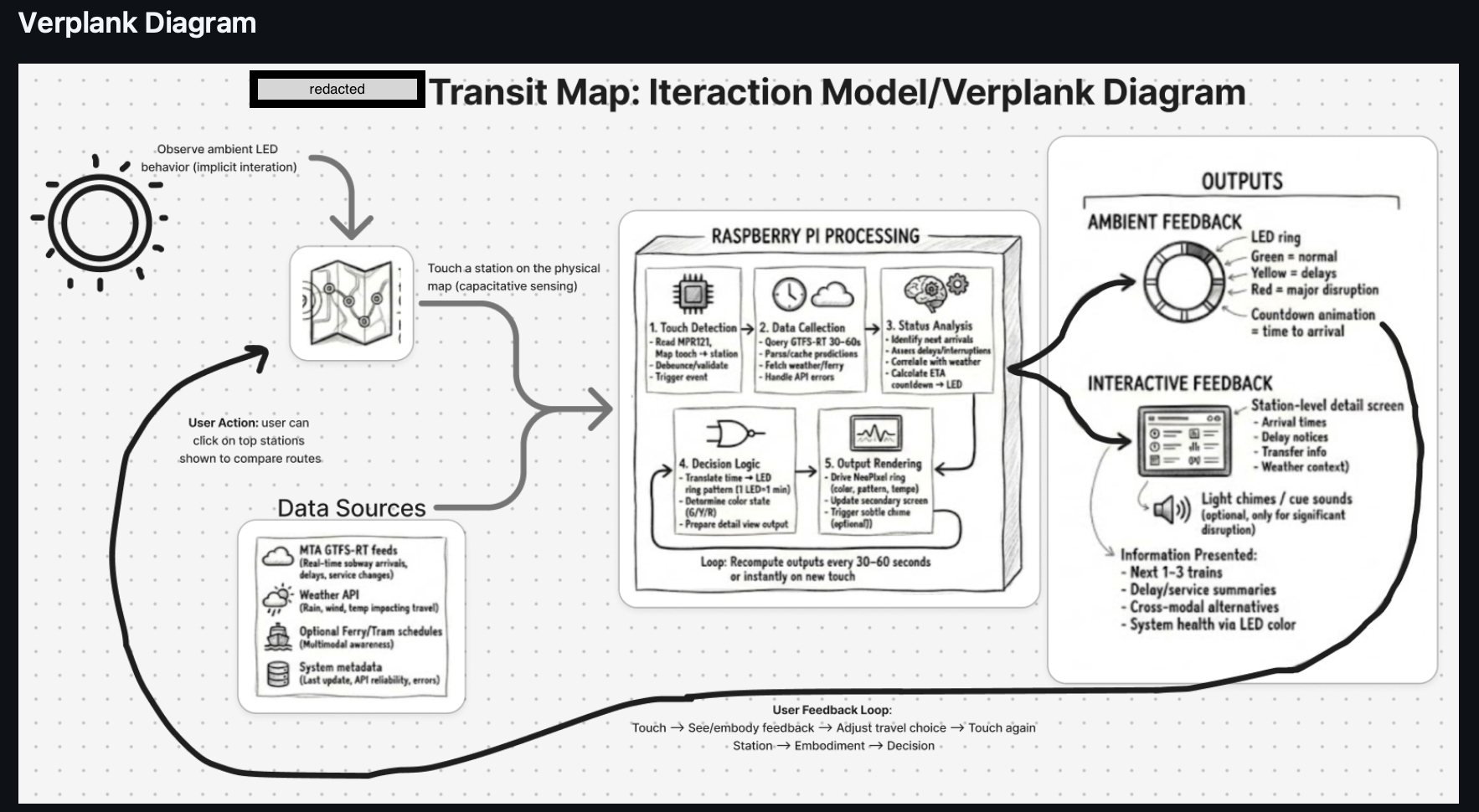}};
  \node[ttl, text width=5.8cm] at (13.4,3.9) {(b) repair by restitching};
  \node[lab, text width=5.8cm] at (13.4,-0.1) {generated diagram drawn and written over};
  \node[anchor=south west, inner sep=0] (c) at (16.8,0) {\includegraphics[height=3.2cm]{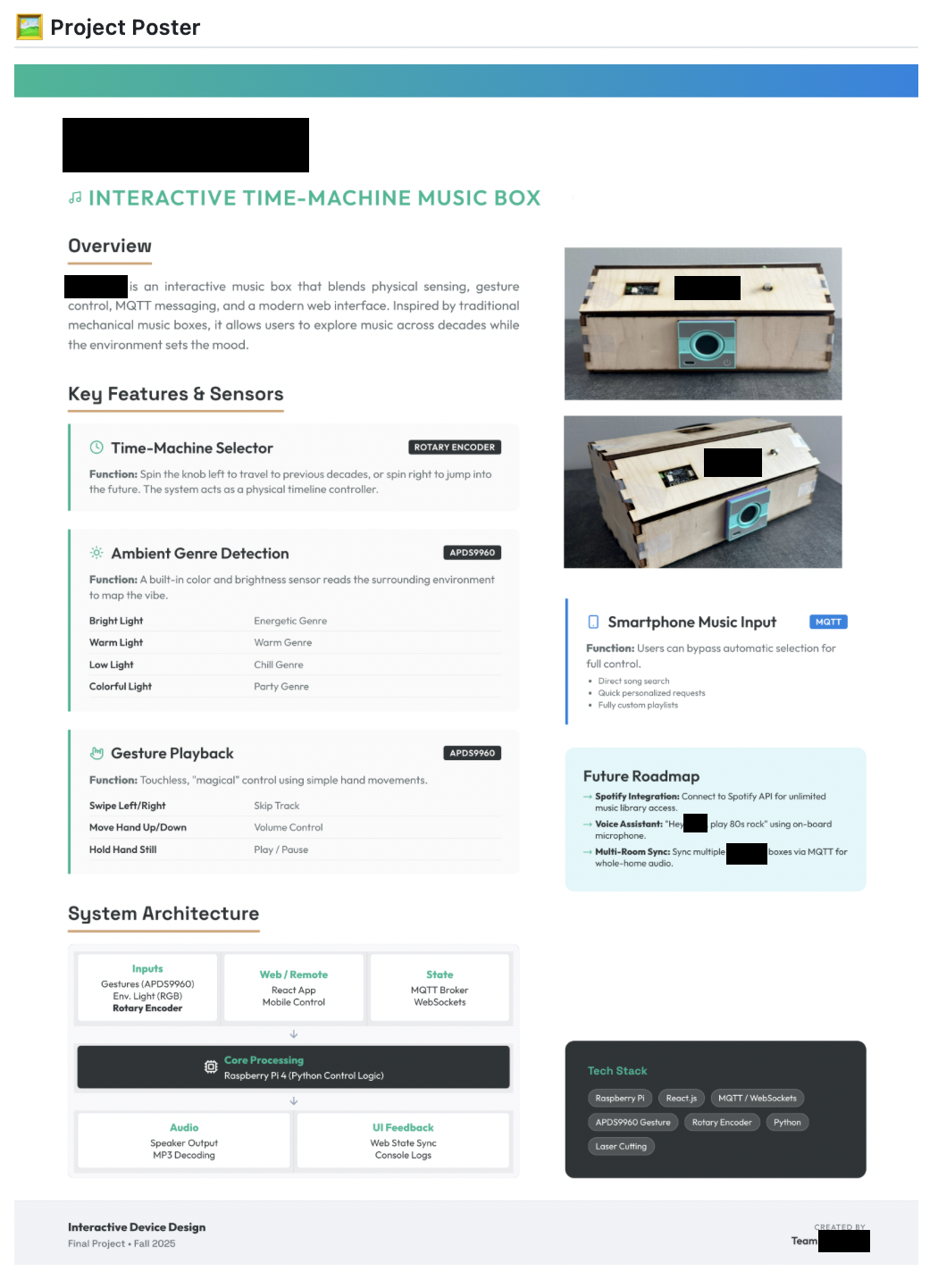}};
  \node[ttl, text width=4.4cm] at (17.95,3.9) {(c) repair by reworking};
  \node[lab, text width=3.2cm] at (17.95,-0.1) {generated poster rewritten};
\end{tikzpicture}}
\caption{Three teams recaptured design intent by repair, correcting generated work with knowledge they held. (a)~Redoing: (a.1)~generated idea sketches a team kept, with misspelled labels, and (a.2)~the team's hand sketch of the device it chose, each part named and placed. (b)~Restitching: a generated interaction diagram drawn and written over. (c)~Reworking: a generated poster rewritten in a design tool.}
\Description{Three panels in a row, headed repair by redoing, repair by restitching, and repair by reworking. Left, a stack of polished generated device sketches with misspelled labels, with an arrow to a hand-drawn sketch of a device case with its speaker, Raspberry Pi, screen, and joystick labelled. Middle, a sketch-style interaction diagram with hand-drawn and generated parts. Right, a clean project poster with names redacted. In each panel a team corrected a generated artifact with what the team knew. The team that kept the generated sketches said of them: it doesn't make sense, but we just, like, kind of skimmed it to be like, okay, it works if you understand the overall concept (P15).}
\label{fig:handins}
\end{figure}

\begin{description}
  \item[RQ1.] Do students' design decisions follow intentions of their own, or directions the tool supplied?
  \item[RQ2.] How do students reassert design intent once the tool has taken part in forming it, and what does the reassertion restore?
  \item[RQ3.] How well can students explain the design decisions in their submissions?
\end{description}

This work contributes an empirical case study of how AI is influencing design and design education. We find that AI tools railroad the design direction of students. Students respond in shallow, cosmetic ways, and also in deeper ways that try to reassert their agency over the AI's tendencies. More concerningly, students use AI to alter the record of their design process, which affects their ability to remember and reflect on their own work. Students showed noticeable uncertainty about what they did and why they did it (``I think we did this''). They wanted to claim agency over the AI, but were not sure they had done so. %

\section{Related Work}
\label{sec:related}
Research on AI in design and computing education reports that it's a mixed bag: on one hand, AI helps speed production; on the other, learning seems to suffer. Reviews of policy and course practice describe a quick move to integration, frameworks for preparing students for AI-native work~\cite{alvarez2026upskilling}, and an open argument about which competencies students now need~\cite{Mao2026designedu, kasneci_chatgpt_2023}. Studies of learning effects find that unguarded access to an AI tool can raise a student's performance during a task and lower it once the model is taken away~\cite{lo_what_2023, bastani2024guardrails}. This evidence comes mostly from single tasks or short sessions with one person working alone~\cite{long_not_2024}, and says little about the history of a design over a semester of team project work. The few studies of how students use AI in actual coursework examine self-initiated use in HCI courses~\cite{kharrufa_potential_2024, sandhaus_student_2024}, image generation in assignments~\cite{maceli_incorporating_2024}, and academic writing workflows~\cite{bodei2026cowriting}. In our earlier study~\cite{sandhaus2025idd}, we interviewed twelve project groups from the previous offering of the course studied here and developed a taxonomy of how students used AI across the design process. In that taxonomy, the benefits concentrated in execution while discovery and reflection gained little. The taxonomy described what design work students did with AI, and their sentiment to it, but not how AI use bore on two things design education particularly values: the student's design intent and the design process itself.

\subsection{Design Intent and Generative AI in Design Education}
\label{sec:related-intent}

 \citet{nelson2012designway} describe design as a culture of inquiry and action concerned with intentional change. In their account, designers work toward a desired state that they help define, rather than solving problems as given, and this intentional stance distinguishes design from problem-solving. 

Related to the concept of design intent is design rationale. Whereas design intent is a property of individual designers, regarding design direction, design rationale is the stated reason for design decisions made during the design process~\cite{kunz1970ibis, maclean1991qoc, moran2020design}. In computer-aided design (CAD) education, design intent has a narrower meaning: building a part so that it changes the way the designer means it to when dimensions are edited~\cite{otey2018designintent}. The concept is needed there because a CAD tool can produce a part of the right shape whose underlying constraints do not capture what the designer meant, so the part breaks when it is edited. Students are taught to close this gap between what they intend and what the tool's affordances lead them to build. Generative AI opens a similar gap. It can produce an artifact that looks like what the student wanted while the decisions behind it were the tool's. We use the term for the designer's intent: what the student set out to make, and why. In each of these traditions, a student's reasons for a design are part of what is taught and assessed, alongside the artifact itself.

Design intent is one reason generative AI use in design courses needs to be studied separately from its use in education generally. Educational responses to generative AI range from prohibition to integration~\cite{lau_ban_2023, daun_how_2023, Mao2026designedu}, and much of the concern centers on academic integrity and assessment~\cite{cotton_chatting_2024, harvey2025teachers}. For design education, a further concern is that generative tools steer users toward conventional options, displacing the student's own intent. This tendency has been documented mainly in creative writing~\cite{doshi2024homogenization, anderson2024homogenization, agarwal2025homogenize} and image generation~\cite{wadinambiarachchi2024fixation, zhou2024genaiart}, and less in product-design coursework.
Three known effects describe how examples and tools steer designers toward particular options. Design fixation is attachment to features of examples a designer has seen~\cite{jansson1991fixation}, and an image generator used during ideation increased it~\cite{wadinambiarachchi2024fixation}. A default effect is the tendency to keep whichever option is preset unless one actively chooses otherwise~\cite{johnson2003defaults}. Homogenization is the convergence of ideas across people who use the same model~\cite{doshi2024homogenization, anderson2024homogenization}.
Exposure to AI-generated ideas can also increase the diversity of human ideas~\cite{ashkinaze2025aiideas}, so the outcome depends in part on how the designer uses the tool.
A student's ability to maintain an intent and direct the process, rather than defer to the AI's suggestions, is therefore a key factor to track in design education.

\subsection{Design Process in Design Education}
\label{sec:rw-process}\label{sec:related-process}

Design education teaches process as well as outcome. A widely taught model is the Double Diamond, first introduced by the UK Design Council in 2004~\cite{designcouncilDoubleDiamondDesign2004}.
The model has four phases (Discover, Define, Develop and Deliver), arranged as two cycles of divergence followed by convergence. In the first diamond, designers investigate a problem broadly before settling on a definition of it. In the second, they generate a range of possible solutions before narrowing to one. The model reflects a long-standing emphasis in design research on exploring alternatives for both the framing of the problem and its solution. \citet{schon1983reflective} treats problem setting as a design activity in its own right, and \citet{dorst2001coevolution} show that problem and solution develop together as designers work.
Studies of designers show that this exploration matters to the quality of a design, and that quality suffers when it is cut short. Experienced designers spend more time scoping problems than students do~\cite{atman2007design}; designers who see an example fixate on its features and generate less varied ideas~\cite{jansson1991fixation}; and designers who develop alternatives in parallel produce better and more varied designs than those who refine a single idea~\cite{dow2010parallel}.

It follows that the record of a design process is not only documentation of the final artifact, such as its code, schematics or CAD files. It is also an account of the design space: which framings of the problem and which solution alternatives were considered, which were tried, and why some were set aside. Which of these activities count as design work depends on what is recorded. \citet{star1999invisible} describe how work becomes visible or invisible according to the systems that keep account of it. Documentation of the final artifact makes the build outcome visible, but not the exploration that preceded it. Design notebooks~\cite{oehlberg2009journals, yang2009sketching}, design rationale notations~\cite{maclean1991qoc} and concept selection matrices~\cite{ulrich2020product} each produce an account of that exploration.

\subsection{Deskilling and the Novice Designer}
\label{sec:rw-deskilling}\label{sec:related-deskilling}

Automation research anticipates the costs of offloading routine work. \citet{bainbridge1983ironies} observed that automating the routine parts of a task leaves the operator responsible for the exceptional cases they are least practised at handling. \citet{parasuraman2010complacency} document a related attentional effect: the more reliably automation performs, the less closely people monitor it. \citet{simkute2025ironies} argue that generative AI reproduces these ironies of automation, shifting users' roles from production to evaluation and tending to make easy tasks easier and hard tasks harder.
Recent studies of knowledge work report the same pattern: frequent users offload more of the analytic effort and report less confidence in their own judgement~\cite{gerlich2025cognitive,lee2025impact}, and self-assessed competence exceeds demonstrated competence~\cite{eleftheriou2026confidence}.

For students, the irony is sharper. An experienced worker who offloads routine work loses skills they already have, but a student may never build them, because the routine work is how the skill is learned. In a field experiment with high school mathematics students, \citet{bastani2024guardrails} found that students using an unrestricted GPT-4 tutor scored 48\% higher than controls during practice but 17\% lower on an exam once AI access was removed, and that they were overly optimistic about how much they had learned. \citet{prather2024widening} observed a split among novice programmers: students who accelerated used generative AI to write code they already intended to write and could ignore unhelpful suggestions, while students who struggled did not benefit in the same way. %
In design, \citet{li_user_2024} find that practitioners consider their own originality secure but see deskilling, displacement and creativity exhaustion as risks for junior designers. Much of the work generative AI can take over, generating alternatives, sketching and building first prototypes, is the divergent work through which students learn to explore a design space (Section~\ref{sec:rw-process}) and, through repetition, grow from juniors into professional designers.

\subsection{Agency and Ownership in Human--AI Co-Creation}
\label{sec:related-agency}
Questions of design intent and process bear on a larger issue: human autonomy in human--AI co-creation. A student who originates a design idea and produces a whizzy prototype, but cannot say why it took its final form, has lost more than an opportunity to build skill. They may also lose the capability to make design decisions without the tool. To pinpoint what is lost, we work from \citeauthor{pugh2020autonomy}'s synthesis of the philosophical literature on autonomy~\cite{pugh2020autonomy}, because it treats understanding as part of autonomous choice. It sorts autonomy into two dimensions, each corresponding to something design education already teaches and assesses. \emph{Decisional} autonomy asks whether an agent is making their own decisions, and has a \emph{cognitive} element and a \emph{reflective} element. The cognitive element requires adequate understanding of the available options. In design terms, this is knowledge of the design space, which the divergent phases of the design process exist to build (Section~\ref{sec:related-process}). The reflective element requires that the motivating desire be the agent's own rather than an ``impostor desire'' with the wrong causal history, as when a student shown a polished AI rendering comes to prefer it without the direction ever having been theirs. This is the question a studio critic asks with ``why this?''~\cite{schon1987educating}. \emph{Practical} autonomy asks whether the agent can then act on the decision. It separates \emph{negative freedom}, the absence of constraint, from \emph{positive freedom}, the possession of the capacities that acting requires. For a design student, positive freedom is the ability to build and revise what they specified, which is the capacity the deskilling literature describes being lost (Section~\ref{sec:related-deskilling}).

Autonomy in a technical setting is also a question about \textit{architecture}. \citet{lessig2006code} lists four forces that regulate conduct: law, social norms, the market, and architecture, which in software is code. A generative tool regulates design in this sense, through what it makes easy to produce. Most empirical work on human--AI co-creation studies steering, meaning how a designer gets from intent to output~\cite{Zhang2025agency, Zamfirescu-Pereira2023-sj}.

Authorship has been studied mostly at the level of the individual and single artifacts. \citet{draxler2024ghostwriter} report the ghostwriter effect, in which participants did not perceive ownership of AI-generated text yet still declared themselves its authors, separating the feeling of ownership from the claim of authorship. Policies, tools, and contribution taxonomies ask people to declare their AI use~\cite{ACM-Publications-Board2023-wp, ahmetoglu2026daisy, Imteyaz2026-nobody}, while \citet{xia2026clever} find that concealing AI use can itself read as competence in a workplace. Misattributing the source of an idea also happens without AI, through cryptomnesia~\cite{brown1989cryptomnesia, marsh1997unconscious} and in group ideation~\cite{nijstad2006groupcreativity}. Because work on AI and authorship concerns individuals working alone, what happens to a shared design record when AI works between team members is barely examined.
 \section{Setting and Method}
\label{sec:method}

\subsection{The Course}
\begin{figure}[t]
\centering
\resizebox{\textwidth}{!}{%
\begin{tikzpicture}[x=1cm,y=1cm,
  stp/.style={draw, fill=gray!12, minimum width=2.8cm, minimum height=0.9cm, font=\normalsize, align=center, text depth=0.1ex},
  meant/.style={text width=3.0cm, align=center, font=\small, execute at begin node={\hyphenpenalty=10000\relax}},
  ai/.style={draw, dashed, draw=gray!90!black, text=black, text width=2.8cm, align=center, font=\small, inner sep=3pt, execute at begin node={\hyphenpenalty=10000\relax}}]
  \foreach \i/\name in {0/{Sketch and\\storyboard}, 1/{Wizard of Oz\\test}, 2/{Build the\\prototype}, 3/{Diagram and\\write-up}, 4/{Hand in,\\graded}}
    \node[stp] (s\i) at (\i*3.2,0) {\name};
  \foreach \i in {0,1,2,3} { \pgfmathtruncatemacro{\j}{\i+1} \draw[->, thick] (s\i) -- (s\j); }
  \draw[->, thick] (s4.north) .. controls (12.8,1.3) and (0,1.3) .. (s0.north) node[pos=0.5, above, font=\small] {next lab, six times, then the final project};
  \node[font=\normalsize\scshape, anchor=east] at (-1.6,-1.05) {built to show};
  \foreach \i/\txt in {0/{the idea, and why this one}, 1/{the interaction before any code}, 2/{that it works}, 3/{how it works and what was decided}, 4/{a record of who did what}}
    \node[meant] at (\i*3.2,-1.05) {\txt};
  \node[font=\normalsize\scshape, anchor=east, text=gray!40!black] at (-1.6,-2.2) {now often};
  \foreach \i/\txt in {0/{generated as an image}, 1/{skipped, or a generated screen}, 2/{code written by the AI}, 3/{diagram and text generated}, 4/{looks complete, shows nothing}}
    \node[ai] at (\i*3.2,-2.2) {\txt};
  \draw[dashed, thick, gray!90!black] (-1.4,-2.95) -- (14.2,-2.95) node[pos=0.5, below, font=\small, text=gray!40!black] {the steps made to show intent are the ones the AI fills};
\end{tikzpicture}}
\caption{The lab steps that were built to show a student's thinking are the ones the AI can now fill. One two-week lab, repeated six times before a team final project: its five steps (top), what each was designed to make visible (middle), and what participants said the AI now produced (bottom).}
\Description{Five boxes in a row for the steps of a lab with an arrow looping back, a row of what each step was built to show, and a dashed-border row of what the AI now produces at each step. From left to right the steps are: sketch and storyboard; Wizard of Oz test; build the prototype; diagram and write-up; hand in, graded. The arrow loops from the last step back to the first and is labeled next lab, six times, then the final project. Under each step, the row labeled built to show reads: the idea, and why this one; the interaction before any code; that it works; how it works and what was decided; a record of who did what. The dashed row labeled now often reads: generated as an image; skipped, or a generated screen; code written by the AI; diagram and text generated; looks complete, shows nothing. The steps that were built to show a student's intent are the steps the AI can now fill, so a lab can look complete while showing nothing about what the student intended.}
\label{fig:course}
\end{figure}
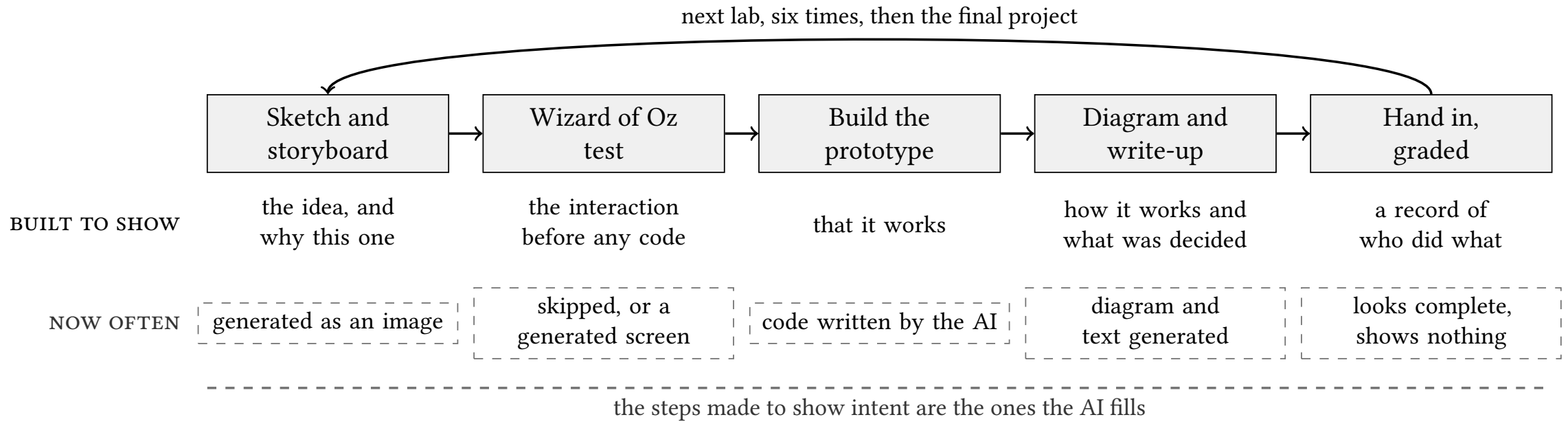
 
We studied Interactive Device Design, a master's-level, project-based course in prototyping and interaction design. Students work through six two-week labs and a self-directed final project that fills the last third of the semester. Each lab runs twice, as a part A and a part B, and only part B is graded, so a team repeats the same activity with more testing in between. Every lab ends in a working physical--digital prototype built on single-board computers with sensors and actuators. Teams document each prototype in a course repository that teaching assistants grade by reading. Students work alone or in teams of two to four, arrive from mixed disciplinary backgrounds, and mostly have no prior hardware experience. We studied the course offering in Fall 2025, with 53 students enrolled at the start of the semester. Generative AI use was permitted throughout, following class policy on attribution, and was part of everyday practice. %

\subsection{Participants and Interviews}
We interviewed eighteen students from the Fall 2025 course, in individual semi-structured sessions of up to about an hour. Participants were recruited from the course Slack channel in the semester after the course was taught and already graded, with the incentive of a gift card raffle entry. All eighteen completed a pre-class skills survey, and Table~\ref{tab:participants} in Appendix~\ref{app:tables} reports the per-item self-ratings. Self-ratings were lowest for electrical hardware and widest for backend coding. Sixteen participants did their final project in teams of two to four, and two worked alone. Six of the people we interviewed came in pairs from the same final project team: P7 with P9, P10 with P13, and P15 with P16, which gives a within-team view of the same project.

Each interview was an artifact walk-through, in which the participant shared their screen with the course repository open and, where the logs survived, their AI chat history, and we moved through the submissions lab by lab. Members of the teaching team ran the interviews after final grades were released, so participants already knew their interviewer and disclosure of AI use had no academic consequence. We transcribed and anonymised the recordings, except for three interviews where we took detailed research notes instead.

We refer to the repository and the chat logs together as the record. The walk-through is a form of stimulated recall~\cite{lyle2003stimulated, dempsey2010stimulated}, with a record the students made during the course and not one made for the interview, so the record could contradict a student's account as well as cue it.

\subsection{Analysis}

We analysed the interviews with an automated, inductive, human-in-the-loop coding pass  followed by conventional human sensemaking by the first three authors. In the coding pass, large language model (LLM) coders applied and extended an inductive code system across the transcripts and the interview notes, in the manner recent work on model-assisted qualitative analysis describes~\cite{gao2024collabcoder, xiao_supporting_2023, dai2023llmloop, depaoli2024inductive}. We adjudicated the code system at fixed checkpoints and made every code-system decision ourselves over the course of three weeks, using  \citeauthor{pugh2020autonomy}'s account of autonomy~\cite{pugh2020autonomy} as the initial lens for sorting them. The data had 91 codes at the end in four clusters. Following the guidance for interpretive coding in HCI, we treat agreement as a matter of discussion and decision at the checkpoints rather than of a statistic~\cite{mcdonald2019reliability}. The coders were Claude Sonnet 4.6 agents run through Claude Code, three per transcript and a fourth that compared their outputs. Their instructions, with the research questions and the autonomy lens they were given, are public at \url{https://github.com/HaukeCornell/interview-coding-pipeline/tree/main/idd-genai-design-autonomy}.

Two authors, one of whom had not taken part in the coding, independently checked the passages behind the participant counts for a stratified sample of 61 of the 183 participant--code pairs. They agreed on 58 pairs (95\%), considered sufficiently high accuracy, and removed one participant from one count where they did not agree with the model's code. Appendix~\ref{app:method} reports the division of labour and the check in full, and the supplementary material gives the codebook, example excerpts for each printed count, and the 61 checked pairs with both readers' judgements.

The sensemaking was done by hand in two major sessions. In the first, the first three authors worked through the printed codebook with the transcripts beside it, so each code could be read in the passage it had been assigned to. In the second, we wrote the codes bearing on how students governed their use of AI onto cards, each with its verbatim instances and participant IDs, clustered the cards on a shared board by affinity~\cite{holtzblatt2017contextual, lucero2015affinity}, and wrote notes and memos throughout both passes~\cite{charmaz2006constructing, braun2006thematic}. In the sensemaking process we also had the material from the walk-throughs and checked what students said in the interviews against the chat logs they had submitted and their GitHub repositories. The sessions produced the two families of rules in Section~\ref{sec:steering}, the five postures of Section~\ref{sec:postures}, and the line between \emph{design intent cosmetics} and \emph{design intent recapture}. Quotes are verbatim except for light editing (Appendix~\ref{app:method}).

\subsection{Ethics}
\label{sec:ethics}

The research was approved as exempt by the university's Institutional Review Board. Consent covers transcription, removal of personally identifying information, and sharing of de-identified data with the research community, and commits to anonymising GitHub usernames and any proprietary code. We anonymised the transcripts before coding, and as an additional step we also removed the first names of teammates spoken aloud. We scheduled interviews only after grade release and told participants that what they disclosed could not affect their standing in a course that was already complete. The cross-checks against repositories and chat logs, for students who consent to the use of that data, were not anonymous, because those records carry students' names.

\section{Findings}
\label{sec:findings}

All eighteen students used AI intensively throughout the class, so how much they used it says little about what happened to their design. We find that in AI saturated work the co-design coupling can erode the design process, and it can also erode the record of the design process. Section~\ref{sec:erosion} reports the first and Section~\ref{sec:record} the second.

Students reasserted design intent in two ways. Section~\ref{sec:cosmetics} reports \emph{design intent cosmetics}, work on the signifiers of design work that restores the feeling of authorship, and Section~\ref{sec:recapture} reports \emph{design intent recapture}, which takes three forms that differ in what they act on. \emph{Repair} acts on the artifact, and we use the word only for the correction of an error or an unsatisfactory artifact with knowledge the student holds. \emph{Steering} acts on the process, through rules for the tool and rules for oneself. \emph{Guarding the idea} acts on the idea, by learning with the tool before deciding or by keeping the tool out of the idea. Table~\ref{tab:taxonomy} in Appendix~\ref{app:tables} gives the taxonomy with the practices and counts under each form, and Section~\ref{sec:postures} shows that the same students did both kinds. The test we use to separate cosmetics from recapture is whether the student can afterwards state an intent the AI did not supply, name an alternative they set aside, or explain why a decision went the way it did. Section~\ref{sec:influences} reports the influences from outside the students that pushed their AI use toward erosion.

\subsection{Finding 1: AI Can Railroad the Design Process}
\label{sec:erosion}\label{sec:hyperafford}

A generative model is a design material in the sense the field has used for machine learning~\cite{dove2017material, yildirim2022material}. What it produces is a set of options for a person to take up, with no intention behind them~\cite{kirkpatrick2026talking}. In this case it biases a design toward the directions it makes easier to do, and we call this \emph{AI hyperaffording design direction}.

We reserve \emph{erosion of design intent} for the narrower case in which the AI set a direction and the student had no aim of their own to hold it against. P11 and P17 each described such a lab. For a lab that connected two single-board computers, P11's team had \pq{no, like, really unique idea}{P11}, asked ChatGPT, and took up its suggestion of Morse code, \pq{And I don't think it was, like, an original thought of our own}{P11}. The suggestion \pq{kind of, like, guided us this whole\ldots{} this entire lab}{P11}. Asked whether one lab was more the AI's work than their own, P17 said the AI \pq{definitely did kind of create the\ldots{} do the design decisions for me, because I wasn't very set on, like, what I wanted this project to be}{P17}.

\begin{figure}[t]
\centering
\includegraphics[width=0.78\textwidth]{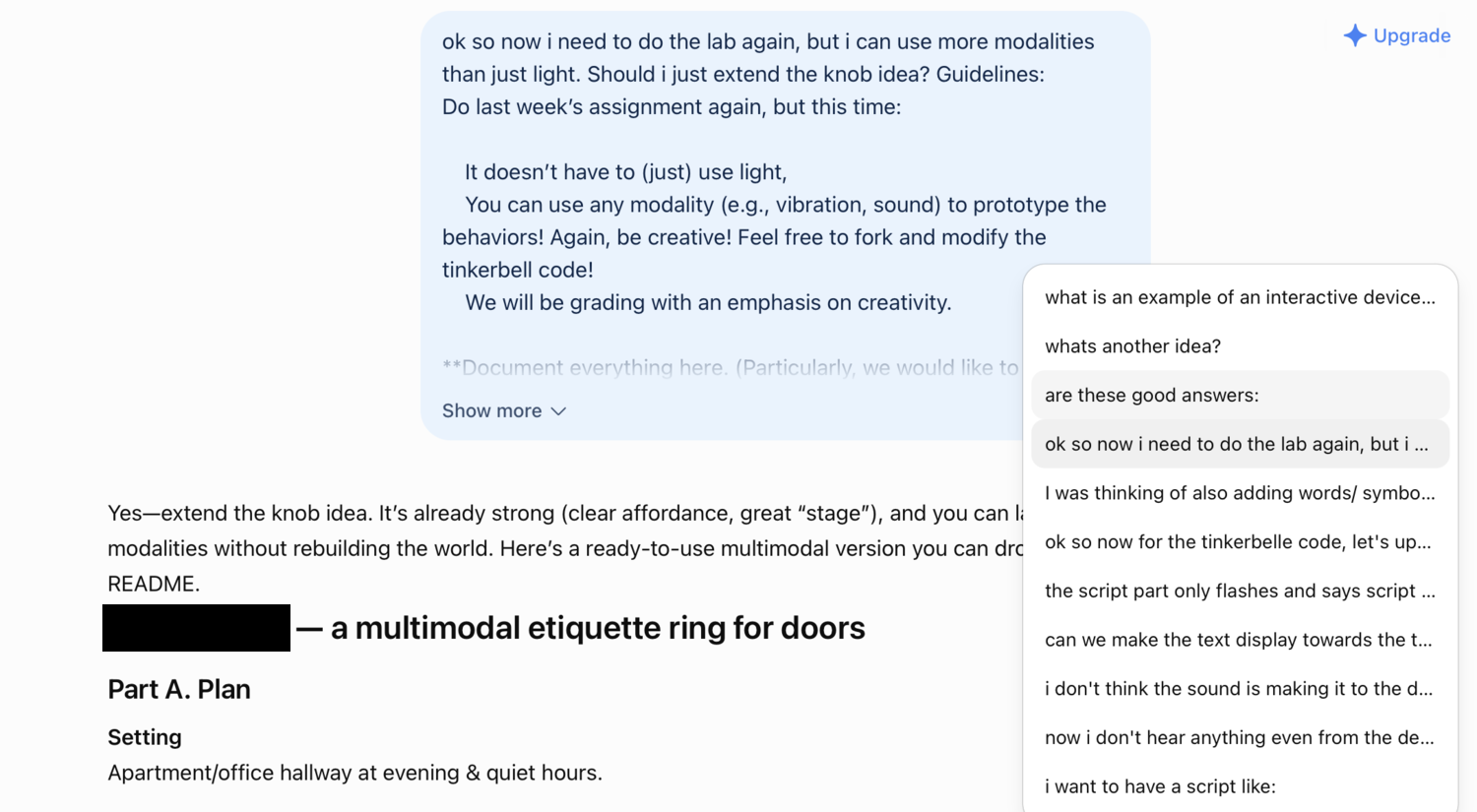}\\[1pt]
{\small (a)}\\[6pt]
\begin{minipage}[b]{0.27\textwidth}\centering
  \includegraphics[width=\linewidth]{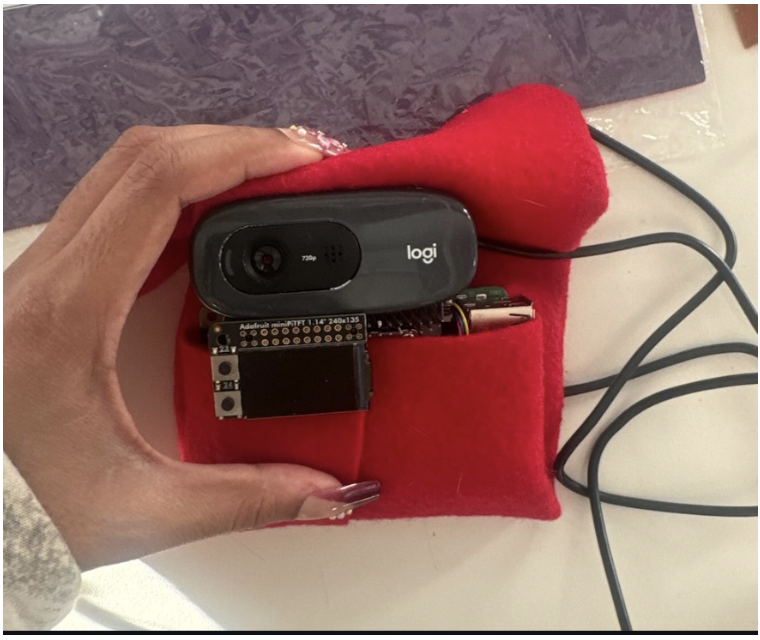}\\[1pt]\small (b.1)
\end{minipage}\hspace{0.02\textwidth}
\begin{minipage}[b]{0.36\textwidth}\centering
  \includegraphics[width=\linewidth]{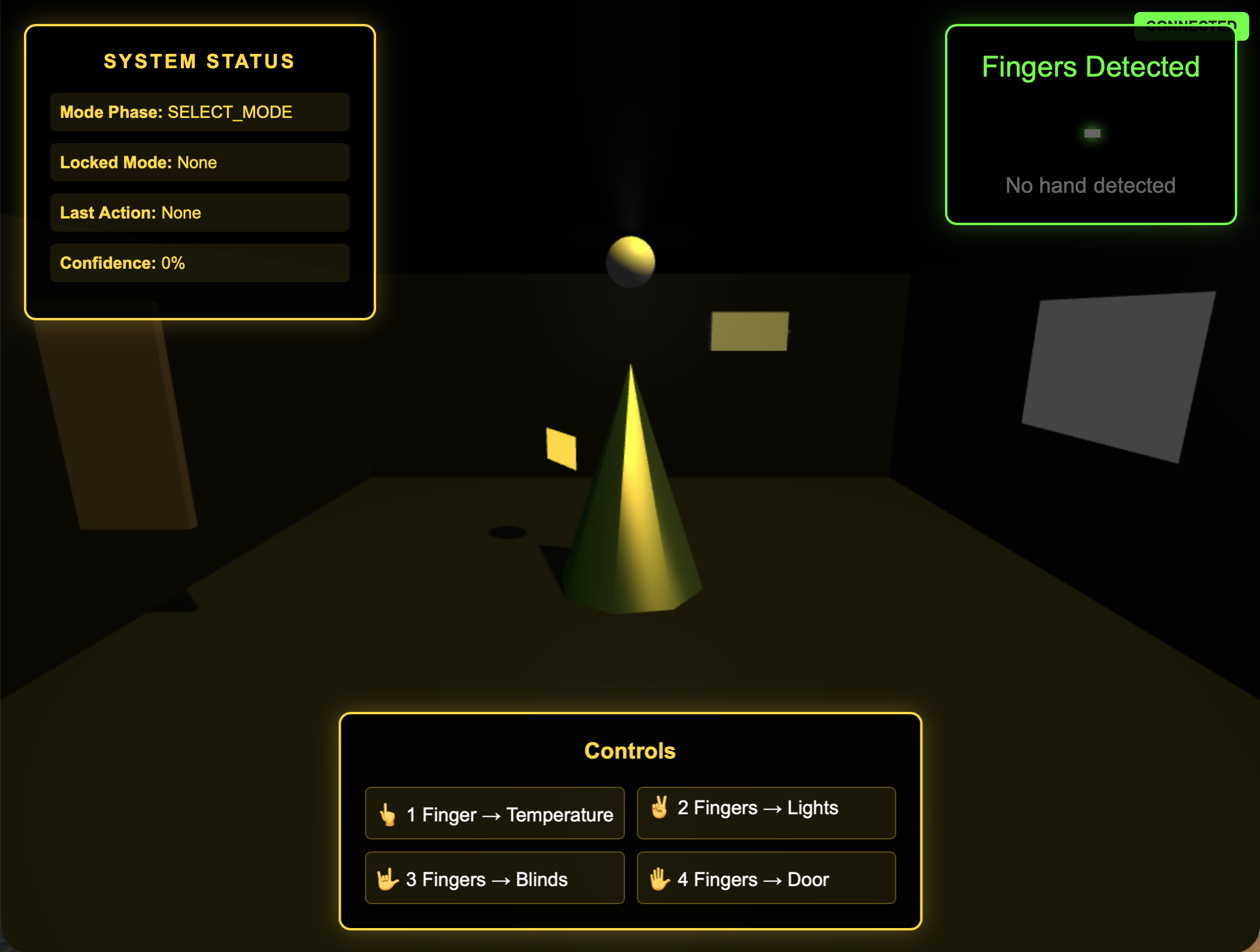}\\[1pt]\small (b.2)
\end{minipage}\hspace{0.02\textwidth}
\begin{minipage}[b]{0.30\textwidth}\centering
  \includegraphics[width=\linewidth]{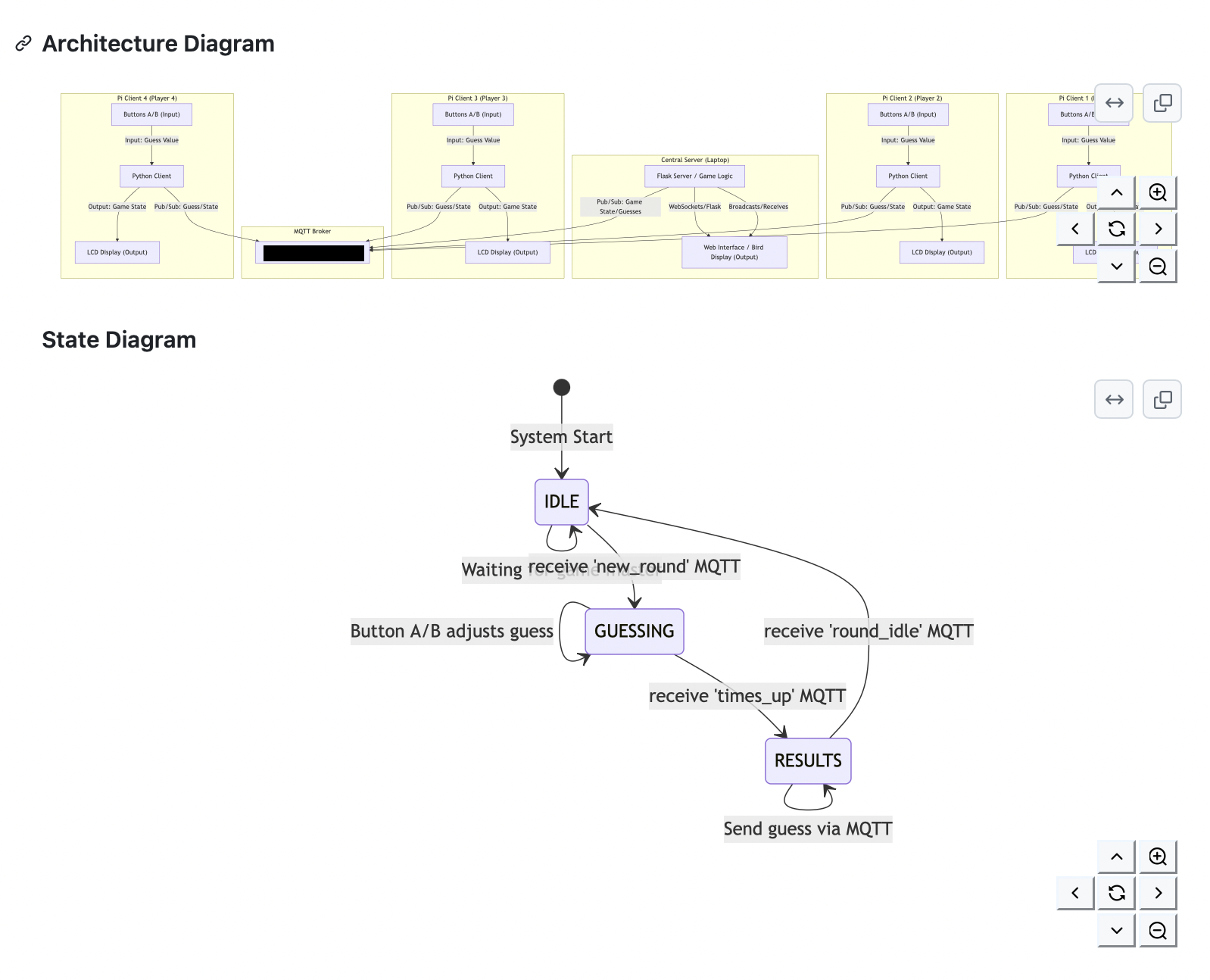}\\[1pt]\small (c)
\end{minipage}\\[6pt]
\includegraphics[width=\textwidth]{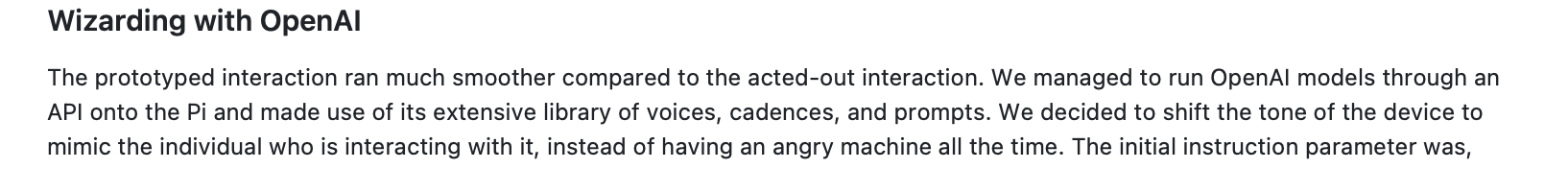}\\[1pt]
{\small (d)}
\caption{The AI set the direction of four designs (\emph{AI hyperaffording design direction}). (a)~Asked whether to extend an earlier idea for a lab brief that rewards creativity, the AI answers yes, names the device (redacted), and returns a plan formatted for the README. (b.1)~A webcam on a Raspberry Pi and (b.2)~the rendered 3D room the team built as its interface. (c)~A lab exercise documented as a four-device networked system. (d)~A Wizard of Oz exercise replaced by an interaction run through an LLM, whose voices then set the device's tone.}
\Description{Four groups of panels. A chat window in which the student's message quotes the assignment and asks whether to extend the knob idea, and the AI replies yes, extend the knob idea, and begins a plan under a product name, which is blacked out; the chat history in a side panel lists earlier requests for ideas. A webcam and a small computer in red felt next to a dark rendered 3D room with finger-count controls. A generated system diagram with four client boxes, a broker whose address is blacked out, and a server, above a state diagram that cycles through idle, guessing, and results. A heading reading wizarding with OpenAI above a paragraph saying the prototyped interaction ran smoother than the acted-out one and that the team used the AI's library of voices and shifted the device's tone. Each example shows a direction the AI supplied ready-made: extending an earlier idea, an interface on a screen, a larger networked system, and a test run through an AI tool in place of an acted-out one.}
\label{fig:hyperafford}
\end{figure}

Students were aware of the AI's tendency to regress toward the mean, \pq{AI can only generate something typical from that particular field}{P8}. P16's team noticed the AI's fixation on one idea and recalled how they worked against it over three rounds, \pq{the third round, we basically were like, we want different ideas for each one that are, like, completely different, like, fields\ldots{}}{P16}. However, some teams felt comfortable abdicating even high-level project directions. P11 pasted a lab brief into the chat, including the line that grading would reward creativity, and asked whether to extend an earlier idea. The AI answered yes, named the device, and returned a plan formatted to paste straight into the README (Figure~\ref{fig:hyperafford}a). We also found that students narrowed their design exploration in response to the AI's advice. P18 wanted a sign-language system that handled words, and the AI advised against it, \pq{the LLM basically said, this is going to take a very long time\ldots{} I recommend you do letters instead}{P18}. P18 built the letter version and gave speed as the reason, \pq{it's faster and more convenient for me to figure out how I need to do something, especially if I don't know how to do it}{P18}. P18 still described the decision as their own.

Another phenomenon we noted was a bias toward larger screens and HTML-based designs. The labs make very limited use of screen-based interaction, because the course is about devices, but the AI tended to steer students toward user experience (UX) solutions that ran largely on a laptop screen (Figure~\ref{fig:hyperafford}). For example, a team whose device was a webcam on a Raspberry Pi built a 3D room on screen around it instead of a physical demonstration with the class's lights, LED strips, and speakers. Another team documented a lab exercise as a four-device networked system. P11's interface went from \pq{three rectangles on a page}{P11} to generated screens with almost nothing in between, and the device's interface ended as a screen (Figure~\ref{fig:teaser}a.3).
 
Another bias of the AI was to skip straight to code generation. This went against the guidance of the course, which emphasizes quick, low-fidelity methods such as Wizard of Oz to explore an interaction before anything is built or generated, and wireframing so a screen exists before code. With building this easy, P5's team went straight to a working prototype, \pq{that kind of led us down the path of, like, hey, if we can do it, might as well just do it}{P5, on building the real interaction rather than faking it first}. The team's write-up also shows this immediate leap to code, and it shows that the device's tone followed the library of voices the AI's interface offered, although the AI cannot judge how well a voice suits the application (Figure~\ref{fig:hyperafford}d).

\subsection{Finding 2: AI Obscures the Record of the Design Process}
\label{sec:record}

\paragraph{With the AI in every step, no team member had the full record.}\label{sec:teams}
Generative models were used at every stage of these projects, from the brainstorm from a parts list to the final poster (see \autoref{fig:course}). Our earlier study of this course found the same spread~\cite{sandhaus2025idd}.
Inside teams, the tool's presence changed how work was shared and recorded in four ways no member had decided on. Shared assistant accounts, assistant memory, the AI merging teammates' contributions, and early sketches made after the build left no member with a full record of the project. Table~\ref{tab:erosion-practices} lists the practices involved.
\begin{figure*}[t]
\centering
\includegraphics[width=\textwidth]{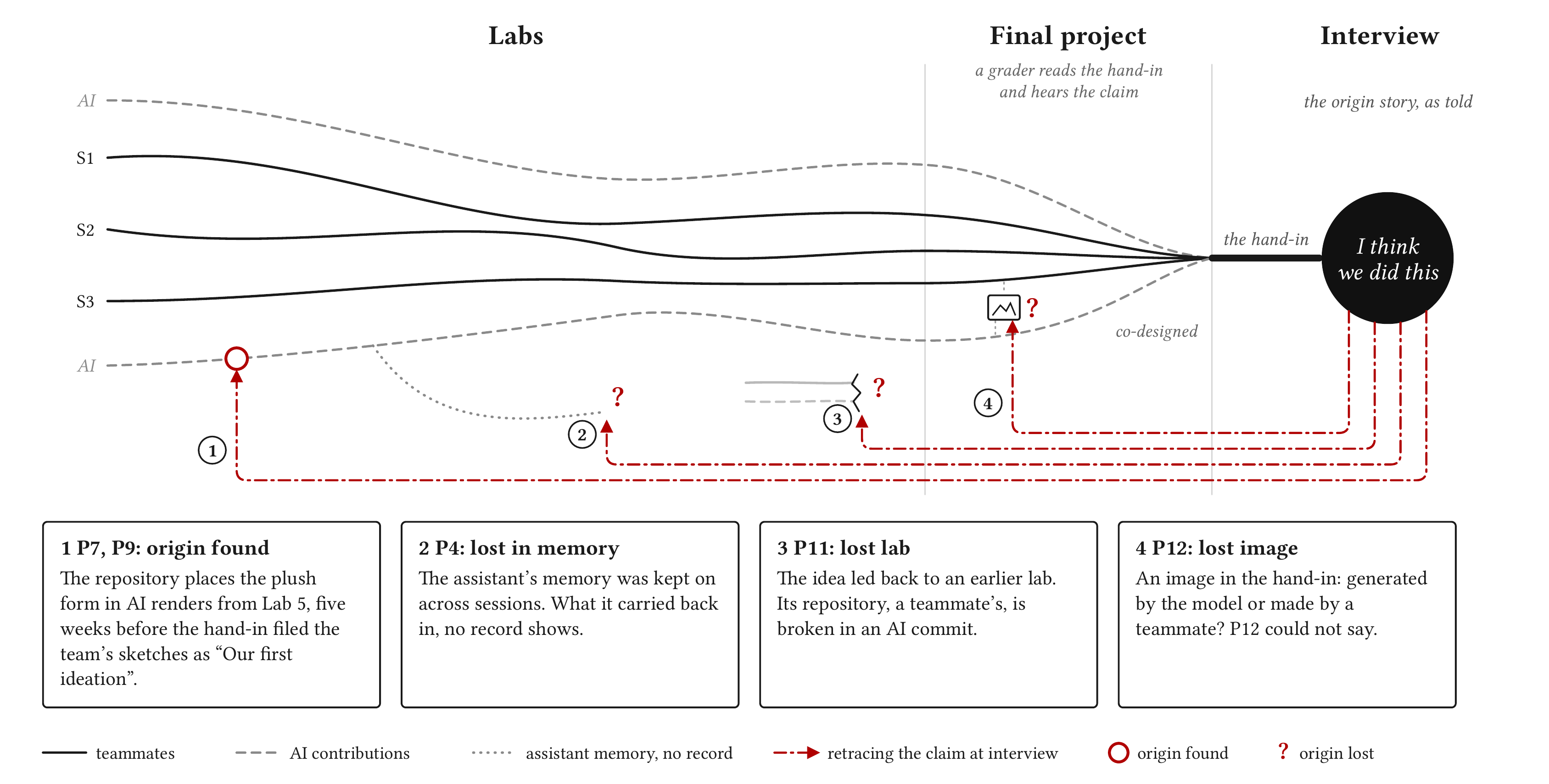}
\caption{Where a final project idea truly came from could rarely be traced, even with the record open. Solid lines are teammates (S1 to S3) and dashed lines AI contributions, and vertical position has no meaning; they merge into the hand-in, and asked where the idea came from, each participant claimed it for themselves or their team (\emph{I think we did this}). Red arrows follow each claim back through the record. (1)~P7 and P9: the only trace that reaches an origin, AI renders from Lab~5. (2)~P4: assistant memory brought earlier material back across sessions with no record. (3)~P11: the trace ends at an earlier lab whose repository is broken in an AI commit. (4)~P12, who could not say whether an image in the team's documentation was generated or a teammate's. The four cases are all those in which the account of the final project's origin could not be reconciled with the record.}
\Description{An illustration in three columns: labs, final project, and interview. Three solid lines labelled S1 to S3 are teammates, and two dashed lines labelled AI are AI contributions. The five lines run across the labs and the final project and join into one thick line, the hand-in, which ends at a black circle in the interview column reading: I think we did this. Four red dash-dotted arrows leave the circle, run under the lines, and rise to the point where each trace ends; each is numbered and has a box below. Case 1, P7 and P9: the arrow ends at a red ring on the lower AI line in the labs; the box says the repository places the plush form in AI renders from Lab 5, five weeks before the hand-in filed the team's sketches as our first ideation. Case 2, P4: a dotted line, assistant memory, leaves the AI line and fades out; the arrow ends there at a red question mark; the box says the memory was kept on across sessions and no record shows what it brought back. Case 3, P11: a faded teammate line and a faded AI line stop together at a break mark; the arrow ends there at a red question mark; the box says the idea led back to an earlier lab whose repository, a teammate's, is broken in an AI commit. Case 4, P12: in the final project a small picture sits between a teammate line and an AI line, with a dotted tick to each; the arrow ends there at a red question mark; the box says P12 could not say whether the image was generated by the AI or made by a teammate. A legend defines the line types, the red ring as origin found, and the question mark as origin lost.}
\label{fig:retrace}
\end{figure*}
 
\paragraph{Participants could not recover project origins.} In four cases the account of where the final project came from could not be reconciled with the record (Figure~\ref{fig:retrace}). We treat these as \emph{provenance loss}, which differs from erosion of design intent: a student can hold an intent for an idea whose source they cannot place. For one team the repository contains an earlier appearance of the final project's form that neither member mentioned (Figure~\ref{fig:retrace}, case~1). Asked about the origin of their final project, a soothing ``smart plushie,'' P7 gave a personal account:

\pquote{I always wanted to make something, like, [a smart plushie], and then\ldots{} My teammate also\ldots{} has a lot of plushie in her house, and then we just thought it's, fun to do some projects around there.}{P7}

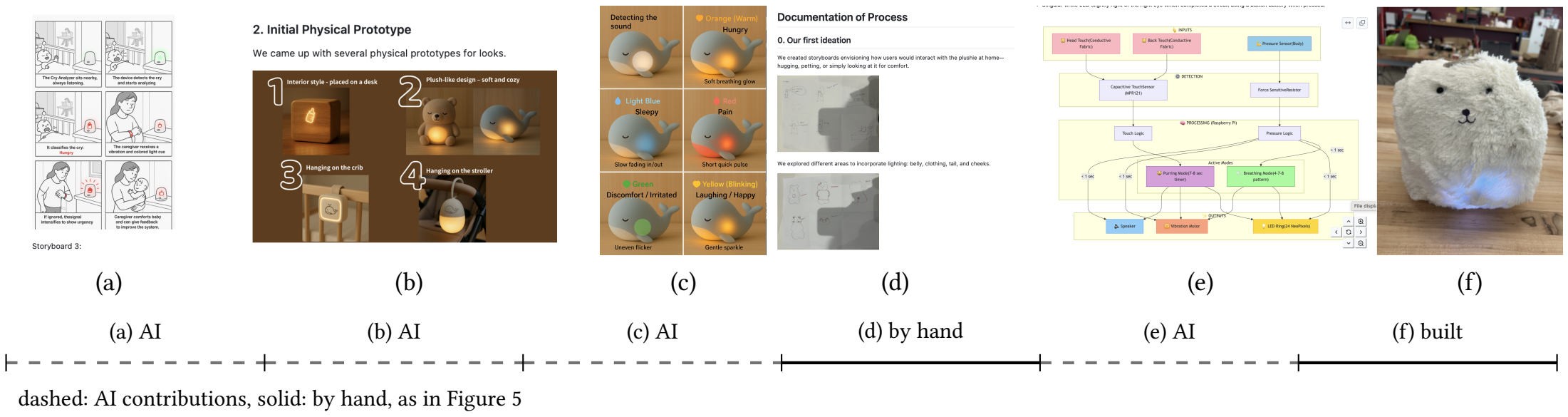
\begin{figure*}[t]
\centering
\resizebox{0.96\textwidth}{!}{%
\begin{minipage}[b]{2.36cm}\centering
  \includegraphics[height=2.7cm]{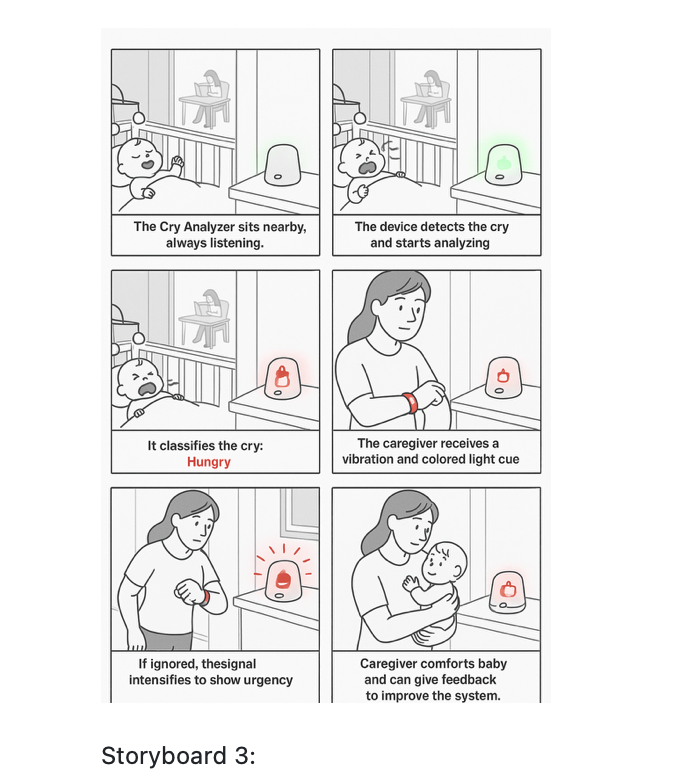}\\[1pt]\small (a)
\end{minipage}\hfill
\begin{minipage}[b]{4.17cm}\centering
  \includegraphics[height=2.7cm]{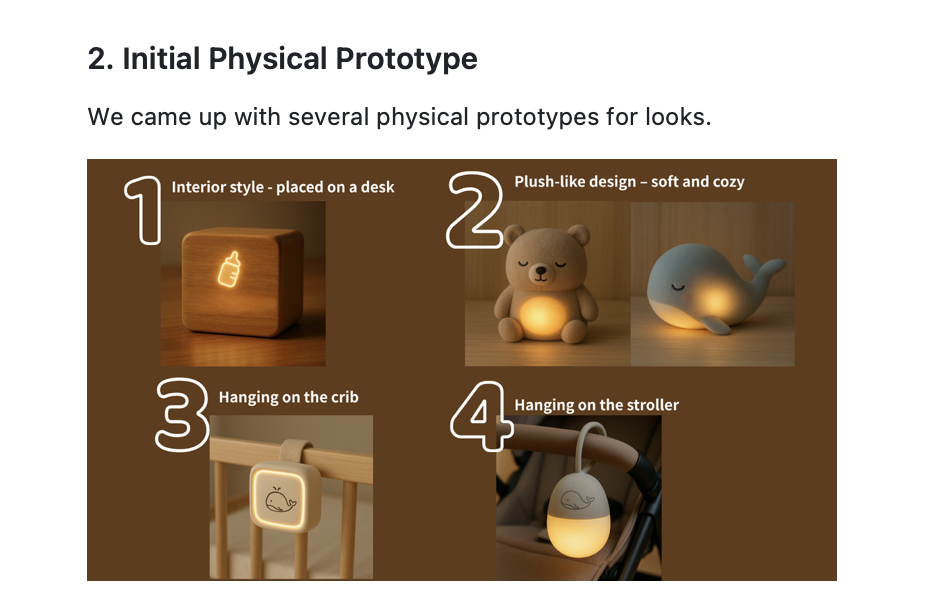}\\[1pt]\small (b)
\end{minipage}\hfill
\begin{minipage}[b]{1.8cm}\centering
  \includegraphics[height=2.7cm]{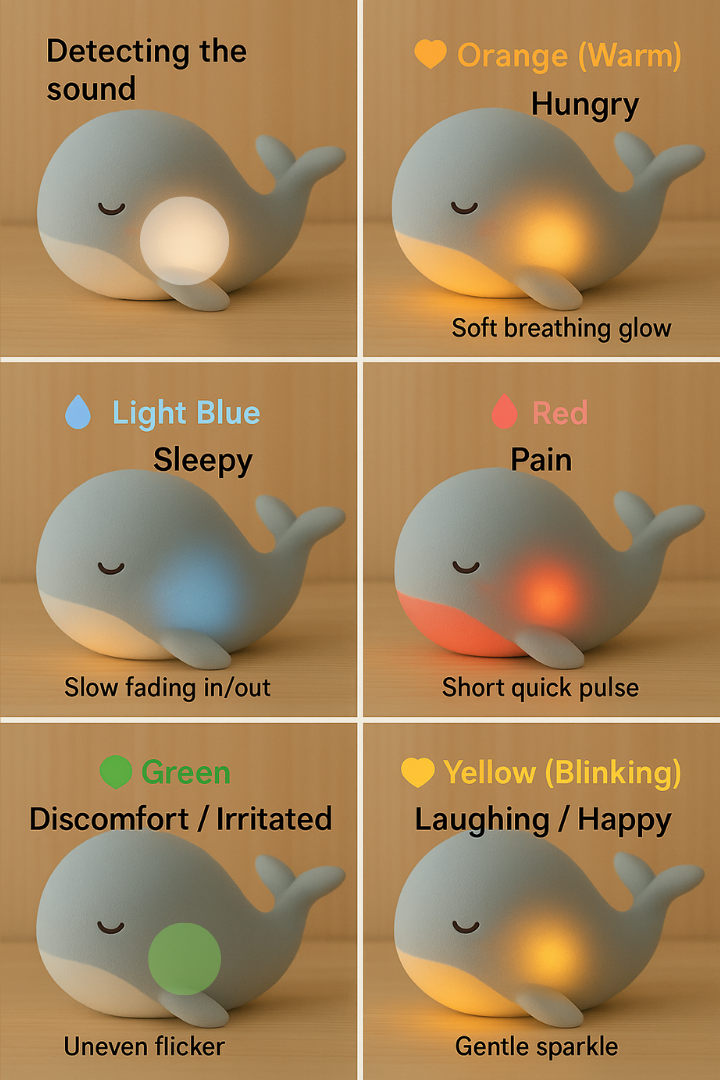}\\[1pt]\small (c)
\end{minipage}\hfill
\begin{minipage}[b]{2.81cm}\centering
  \includegraphics[height=2.7cm]{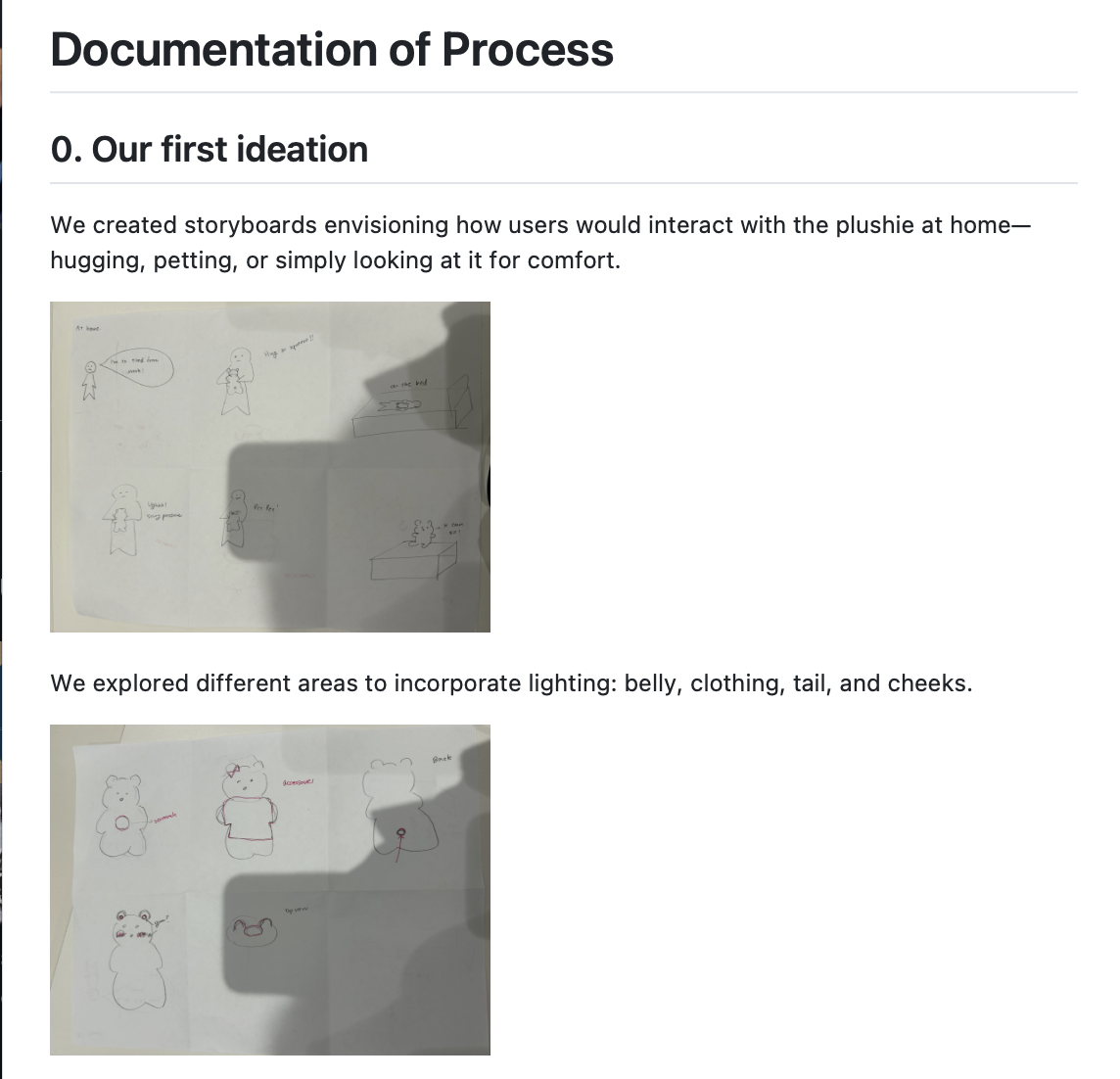}\\[1pt]\small (d)
\end{minipage}\hfill
\begin{minipage}[b]{3.83cm}\centering
  \includegraphics[height=2.7cm]{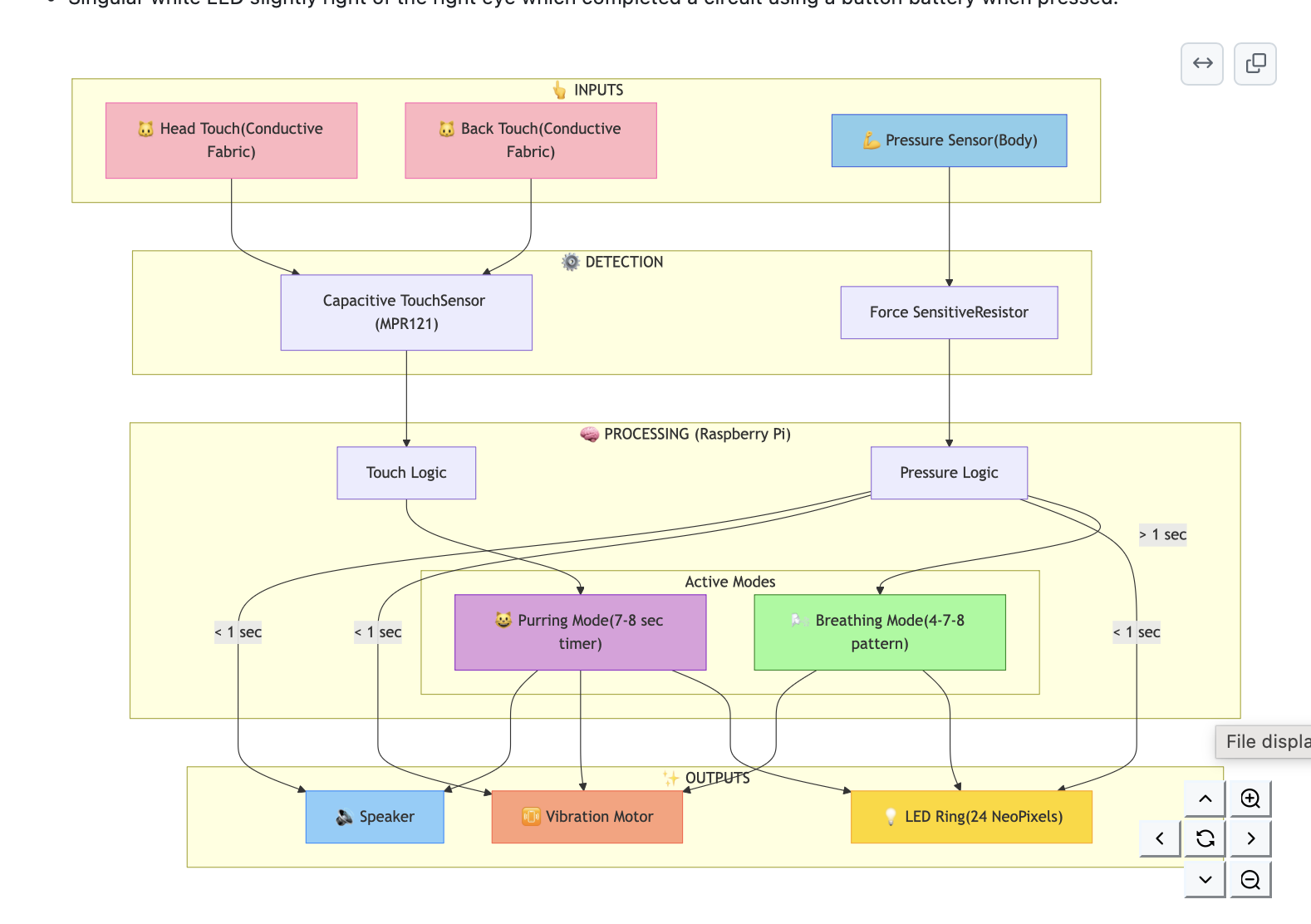}\\[1pt]\small (e)
\end{minipage}\hfill
\begin{minipage}[b]{2.03cm}\centering
  \includegraphics[height=2.7cm]{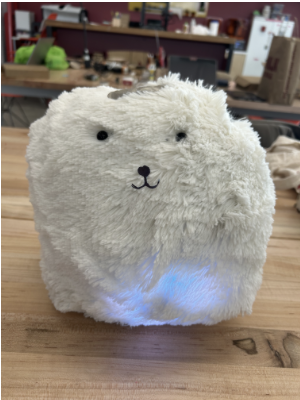}\\[1pt]\small (f)
\end{minipage}}
\\[3pt]
\begin{tikzpicture}[x=1cm,y=1cm]
  \draw[dashed, thick, gray!90!black] (0,0) -- (2.4,0);   \node[font=\scriptsize] at (1.2,0.28) {(a) AI};
  \draw[dashed, thick, gray!90!black] (2.4,0) -- (4.8,0); \node[font=\scriptsize] at (3.6,0.28) {(b) AI};
  \draw[dashed, thick, gray!90!black] (4.8,0) -- (7.2,0); \node[font=\scriptsize] at (6.0,0.28) {(c) AI};
  \draw[thick] (7.2,0) -- (9.6,0);                         \node[font=\scriptsize] at (8.4,0.28) {(d) by hand};
  \draw[dashed, thick, gray!90!black] (9.6,0) -- (12.0,0);\node[font=\scriptsize] at (10.8,0.28) {(e) AI};
  \draw[thick] (12.0,0) -- (14.4,0);                       \node[font=\scriptsize] at (13.2,0.28) {(f) built};
  \foreach \x in {0,2.4,4.8,7.2,9.6,12.0,14.4} \draw (\x,-0.08) -- (\x,0.08);
  \node[font=\scriptsize, anchor=west] at (0,-0.35) {dashed: AI contributions, solid: by hand, as in Figure~\ref{fig:retrace}};
\end{tikzpicture}
\caption{One team's repository has the AI at four of six steps, and the final project's write-up starts at the one step drawn by hand. The panels are in commit order, and the timeline marks the AI-generated steps as in Figure~\ref{fig:retrace}. (a)~Lab~1 storyboard drawn by ChatGPT. (b)~Lab~5 AI-rendered form options, among them a plush bear and a whale with glowing bellies. (c)~Lab~5 AI-rendered light states. (d)~The final project's hand-drawn ideation. (e)~A generated architecture diagram. (f)~The plushie the team built. Panels (d) and (f) entered the repository in one commit, three days after the commit ``everything is working''.}
\Description{Six panels in a row from one team's repository in commit order, running from an AI storyboard, AI form renders and AI light states for an earlier device through hand-drawn ideation and a generated architecture diagram to a photograph of the finished plushie. Panels (a) to (c) are from Lab 1 and Lab 5 and show a baby-cry analyzer. Panel (a) is a six-frame storyboard ChatGPT drew, in which a device beside a crib hears a baby cry, classifies it as hungry, and alerts the caregiver with colored light and a vibrating wristband. Panel (b) shows four form options for the analyzer as a light, among them a plush bear and a whale with glowing bellies. Panel (c) shows a glowing whale-shaped light in six colors, each labeled with a state such as hungry, sleepy or pain. Panels (d) to (f) are from the final project. Panel (d) is hand-drawn storyboards and sketches, among them a bear with its stomach circled for light, which the final project write-up opens with under the heading ``our first ideation''. Panel (e) is a flowchart from head-touch, back-touch and pressure sensors through a Raspberry Pi to purring and breathing modes and on to a speaker, a vibration motor and an LED ring. Panel (f) is a photograph of a white furry plushie lit blue from below. A timeline runs under the panels. It is dashed under (a), (b), (c) and (e), the steps made with AI. It is solid under (d), which was drawn by hand, and under (f), the built plushie. The one hand-drawn step is the one filed as the start. In the interviews neither team member mentioned the Lab 5 renders.}
\label{fig:p7story}
\end{figure*}

Asked whether the idea predated the final project, P7 said no, \pq{I think this is only for the final project}{P7}. P9, the other team member, traced it to a studio group outside the labs, \pq{it was one of the multiple ideas that my studio group had come up with}{P9}. In the repository the concept appears only in the final project, but the form appears five weeks earlier, in AI renders of a bear and a whale with glowing bellies for another device in Lab~5. The final project's write-up opens with hand sketches of a bear whose stomach is circled for light, under the heading ``Our first ideation'', filed after the plushie worked. Neither the write-up nor either interview mentions the Lab~5 renders (Figure~\ref{fig:p7story}).

For an earlier lab P7 gave ChatGPT the team's list of sensors and asked for ideas. P12 also gave the AI the team's parts list for a lab and first described the idea as joint, \pq{I remember the idea is come up with me and AI together\ldots{} I just gave the AI all of the sensors we have}{P12}. Asked whether the first idea the AI generated was the one they used, P12 said some of the AI's ideas at first were not very good and that \pq{I come up with this idea by myself, and asked AI to help me to refine this idea, try to use all of the sensor}{P12}.

Other participants also could not say where a concept had entered the project. The route by which earlier material returns can itself be invisible, \pq{I just didn't turn it off. So my memory feature is always on in my ChatGPT}{P4}. P11 introduced the final project as personal, \pq{I'm just a big subway enthusiast}{P11}, but could not place where it began. P11 recalled \pq{some inkling of something I'd worked on already for a previous lab assignment}{P11} but was \pq{honestly forgetting which lab that might have been}{P11}.

In these projects, the AI changed how much earlier material a project contained and how that material came back. It supplied ideas in quantity, as when P7's team used it to fill out the set of ideas a lab asked for. Assistant memory brought what the AI had learned of a student's preferences from one lab into the next (P4). A team's chat with the AI could sit in one member's account (P15), and teammates kept separate chats, \pq{I had a lot of chats going. I'm not sure how [teammate] worked}{P9}. In group ideation without AI the source of an idea is usually a teammate, who can be asked. In these projects it could be a chat log that one member held, that had been deleted, or that could not be found when we asked for it.

\paragraph{The AI merged the work, and credit did not add up.} In team projects the AI does the integration work that would otherwise show who contributed what:

\pquote{I think I cannot connect the functions together without AI. Coding would not have been possible --- we always used AI to merge teammates' features.}{P2}

The model also stood in for absent members, \pq{if my teammates can't do that, maybe I will think, oh, that's great, I don't have to do the design part --- but if I have to do the design part, I will ask AI to help me}{P12}. The chat can also be private to one member. A flow chart P15's team used was made in a teammate's account, in a tool P15 does not use, \pq{this was on [teammate]'s Gemini. I'm not a Gemini user at all}{P15}.

When we asked participants to divide credit between themselves, their teammates, and the AI, the splits did not add up. P11 gave two at once, \pq{subjectively, split it 50-50, me and my group partner}{P11} against an objective split in which the AI takes the larger share, and noted that the two did not agree. One split did add up:

\pquote{I think it'll honestly be 50-50. But, like, 50 between the teammates, the four of us, and then 50 for the AI --- so the AI would technically get more per person, I guess.}{P16}

The ghostwriter effect reported for individual writing~\cite{draxler2024ghostwriter} appears here in a collective form, a team whose members could not cleanly divide the credit among themselves and the model. One participant realized that a project they had thought unique reused solutions already online, and called it close to plagiarism (P14, from interview notes).

\paragraph{Students took ideas and diagrams from the AI.} The decision to adopt an idea can also run through the tool. P17 asked the AI for five ideas for a project, pasted the parts they did not follow back to it, \pq{what do you mean by this exact thing?}{P17}, and went forth with \pq{whichever idea I like the most, or whichever idea honestly seems the most clear to me}{P17}. The course uses interaction diagrams to make a design intention inspectable, and asked about the diagrams in their repository, P17 said:

\pquote{This is a Verplank diagram\ldots{} I don't think I ever made a Verplank diagram of my own. I think most of them have been AI-generated.}{P17}

\begin{table*}[t]
\caption{Practices and conditions eroded the team record by removing it, replacing it, or leaving it split across members. The table gives who reported each and what the record loses.}
\Description{A three-column table of reported practices, the participants who reported each, and what the record loses, grouped into removing, replacing, and never creating the record. Each practice is reasonable on its own. Together they remove, replace, or never create the evidence any accountability scheme would need.}
\label{tab:erosion-practices}
\small
\begin{tabular}{@{}p{0.36\textwidth}lp{0.44\textwidth}@{}}
\toprule
Practice & Seen in & What the record loses \\
\midrule
\multicolumn{3}{@{}l}{\emph{Removing the record}} \\
Removing AI's style markers from text & P11 & the signal that text was generated \\
Deleting chat logs & P5 & the only record of how the work was done \\
\midrule
\multicolumn{3}{@{}l}{\emph{Replacing the record}} \\
Redrawing generated artifacts by hand & P15 & which parts the team made and which it took from the AI \\
Dividing credit afterwards, from memory & P11, P16 & a guess from memory, in place of a record that does not exist \\
Early sketches generated after the build & P11 & the record now shows a process that did not happen \\
AI supplies the idea and then the reasons for it & P17 & any reason for the choice that does not come from the AI \\
\midrule
\multicolumn{3}{@{}l}{\emph{A record split across members}} \\
Skipping sketches and tests and building the device directly & P5, P11 & the intermediate artifacts (sketches, Wizard of Oz tests) where intention would have shown \\
AI merges teammates' contributions & P2 & anyone who saw the whole \\
AI fills in for skills the team lacks & P12 & the team's knowledge of who could not do a part \\
The group's AI chat is kept in one member's private account & P15 & teammates' access to their project's history \\
So much is generated that the human share is hidden & P17 & which parts a person wrote \\
Fixing and adjusting AI output leaves no trace & P17 & the judgment that went into the output \\
AI may copy existing work without anyone noticing & P14, P15 & any check that the idea is new \\
\bottomrule
\end{tabular}
\end{table*}

\subsection{Finding 3: Some Students Use Design Intent Cosmetics to Signal a Design Process}
\label{sec:cosmetics}

Where students felt the AI had done the work, they worked to restore the feeling of authorship. We call that work \emph{design intent cosmetics} when it acts on the signifiers of design work rather than on the design, as a cosmetic fix changes how an object looks and leaves it as it was. The signifiers are what the course had taught students to read as evidence of design work: the sketch, the hand-drawn diagram, the write-up in one's own voice.
\paragraph{Students redrew the AI's design by hand.} P15's team redrew AI-generated storyboards by hand, and Figure~\ref{fig:teaser}b.1--b.2 shows the same practice on the team's interaction diagram, redrawn one to one:

\pquote{It did just make our group feel better, because we were like, okay, at least we're drawing it up, we're putting in some effort\ldots{} because we generated it with AI, it made us feel like we didn't really do the work, even though this was all our idea, and we just asked it to generate it.}{P15}

P15 mentioned effort before the interviewer used the word, and when asked whether the redrawing was mostly to show effort, said \pq{So I think it was more to reflect effort}{P15}. The idea may have been the team's, as P15 says, but the diagram's structure, its steps and their order, was the AI's. The hand copy kept that structure and produced the artifact a grader would read as the design's origin.

\paragraph{Students added early sketches after the build.} P11's repository presents a first prototype sketch (Figure~\ref{fig:teaser}a.1--a.3) that AI generated from a photograph after the device was finished, \pq{this picture was made after we had already kind of built everything}{P11}. P7's team filed its hand-drawn ideation at the head of the final project write-up, under the heading ``Our first ideation'', after the plushie worked (Figure~\ref{fig:p7story}). Even inside the record the source can be lost, \pq{I think this picture is generated, but I'm not sure. Maybe it's from my teammates}{P12}.

\paragraph{Students removed the tool's marks.} Another participant removed the marks of generation from text, \pq{get rid of all the M dashes\ldots{} I purposely make it sound like my own writing}{P11}. Not every act in this section was about the feeling of authorship. A third participant deleted chat logs by habit, \pq{I just do that, I don't know why, it's so stupid}{P5}, and the effect is the same, since the record no longer shows the tool.

\paragraph{Students kept flawed output.}  In many cases nothing was polished, and the generated artifact goes into the record in place of the student's own work. We use \emph{slop}, a word that came up in the interviews (P5, P14, P17), for generated output that a student judges flawed and keeps anyway (Figure~\ref{fig:handins}a.1). Students could say what was wrong and judged that the artifact still did its job, and time pressure was the usual reason. P9 said of the team's final project:

\pquote{I would look at it and go, oh, I don't like how they did this, but it works. And we didn't have as much time, so it'd be like, okay, it's good enough, we can, like, maybe restructure a little bit.}{P9}

P15's team error-checked a generated artifact and handed in what was left, including known spelling mistakes, because \pq{it's fine, it still makes sense}{P15}. Repeated prompting without a theory of what will change the output of the model belongs here as well, since repeated attempts can leave the design where the model put it. P8 ran the prompt again until something worked, \pq{most of the time it doesn't work. I have to try, like, multiple times}{P8}.

None of these four practices changes what the model contributed, only what teammates, graders and the students themselves can later see. P14 described what these acts respond to:

\pquote{the more I work with AI, the less I feel ownership. I know what I want to do, ChatGPT knows exactly how to implement it. If you give LLM control of what to implement, you lose ownership}{P14, from interview notes}

P11 scrubbed generated text partly to hide the tool, \pq{probably at least 30\% of it is like, okay, make it seem like I didn't use AI for the project}{P11}, and \pq{making sure I don't get, I guess, caught}{P11}. What these practices leave is authorship claimed over a history the student can no longer see.

\subsection{Finding 4: Some Students Perform Design Intent Recapture to Assert More Agency over the AI}
\label{sec:recapture}

\emph{Design intent recapture} leaves the student with an intent, an alternative, or an explanation the model did not supply, and it deepens the work where cosmetics only change its surface. Polishing counts as repair when the student brings knowledge of their own to it, and as cosmetics when the AI set the design and the polishing changes only how it looks. A student can give a personal origin to an idea that came from elsewhere~\cite{johnson1993source}, so for P5, P9 and P18 below we also report what preceded the decision, how the student intervened, and what changed.

\paragraph{Students repaired generated work by redoing, restitching, and reworking it.}\label{sec:repair}
P15's team kept a set of generated idea sketches in its documentation (Figure~\ref{fig:handins}a.1). For the device it chose, P15 said, the team asked the AI for prototype images and redrew them by hand, \pq{because it was, like, more accurate. It would make more sense}{P15}, and \pq{wrote out whatever each thing is}{P15}. The hand sketch in Figure~\ref{fig:handins}a.2 lays out the parts in the case, and the team's write-up gives its reasons for the layout: a joystick in an ergonomic position, a speaker facing the user, and room and ventilation for the Raspberry Pi and a battery. The redrawing in Figure~\ref{fig:teaser}b reproduced the AI's diagram. This one added the team's own account of the hardware. P17's interaction diagram was generated and then restitched by drawing and writing over it (Figure~\ref{fig:handins}b). P2 generated the final poster with a design tool's AI feature, \pq{I gave AI the old features, I mean the music features. I used Figma AI to make the poster --- you type in the product details and it generates it. It did hallucinate some additional things.}{P2} P2 then exported the generated page into the design tool and rewrote it by hand, and that polished version is Figure~\ref{fig:handins}c. P2 separated the team's share from the AI's, \pq{The design decisions and features came from my teammates. The appearance, the product name, and the code came from AI.}{P2} P2's rewrite counts as repair in this sense: the generated poster listed features the team had not designed, and P2 corrected it against the features the team had decided on.

The same knowledge-based correction appears in code and hardware, as when P5 checked the diagram against hardware the team had already wired, removing a power connection that could not be right:

\pquote{at one point, I saw, like, external V\ldots{} 5V power was connected to Arduino at one point, and I was like, that's not true, because the Arduino is being powered by the Raspberry Pi. So, like, I removed that connection.}{P5}

P17 lost time to a model that assumed the wrong hardware version. P17 had an older version of a capacitive touch sensor and traced the problem to the mismatch, \pq{I think Claude thought that I had the newer version, so I think the code from that was, like, really\ldots{} it just messed me up a little bit}{P17}. The AI had not asked, \pq{it doesn't prompt you to, like, ask what version it had\ldots{} what version you own of a prod\ldots{} of a hardware piece}{P17}.

\paragraph{Students steered with rules for the tool and rules for themselves.}\label{sec:steering}
The rules students described fall into two families. The first governs what the AI is given before it generates, what it may change, and which of its outputs are kept. The second governs when to use the tool, how far to let it into the work, and when to stop. These rules are the steering reported in Table~\ref{tab:taxonomy}, and they follow the two dimensions of autonomy~\cite{pugh2020autonomy}: rules for the tool govern what the AI decides (decisional autonomy), and rules for oneself govern the student's own conduct (practical autonomy).

\paragraph{Students directed the AI and grounded it in their own material.} In the most common practice the student enters the prompt with a specification already formed. P2 stated what it depends on, a strong idea to start from, \pq{If I have a strong idea, I will make my idea work with AI. If not, I'll rely on AI more.}{P2} Students with an intent already formed described the tool as a contractor:

\pquote{I think I designed this because the ideation and design, and also the overall code structure was something that my team came up with. But we asked it to fill in the blanks --- it was like a contractor. We told it what to do, mostly.}{P6}

Students also loaded context before prompting, including how the hardware was wired, constraints, reference material, and existing code. P2 supplied examples for a visual style and wanted the result \pq{to feel techy, professional, and clean}{P2}. P5 listed the whole setup, from six peristaltic motors to a Bluetooth speaker, before asking the AI for a Unified Modeling Language (UML) diagram of it in action.

\paragraph{Students curated output and handed checks to tools.} Once output existed, students acted as its editors. P2 described the skill the workflow demanded, \pq{The key skill is to be able to recognize whether the AI output is correct or not, and to verify the outputs are correct, rather than just copy-pasting.}{P2} P7 worked in smaller steps. They asked the AI to draft and rewrote the passages they found unclear or too long. They wrote the parts the AI could not produce, such as bullet points on what testing had shown, and handed those back for the AI to expand. A few teams used AI-written test code as a constraint on later AI work. They ran per-sensor test files first and fed those files back into the prompt, so integration proposals had to fit an interface that had already been checked. P9 gave the AI test code that already worked, \pq{so that it wouldn't try to, like. Add a bunch of stuff that we didn't\ldots{} like, pins that we didn't have}{P9}, and the team's final program uses the pins of its test files.

\paragraph{Students trusted the AI where they could judge it.} Students set their reliance on the AI by their own command of the domain. P6 reviewed generated backend code closely and frontend code barely:

\pquote{for the backend stuff, since I already wrote stuff, I review them pretty decently before I copy-paste it. The front-end stuff? I was like, whatever. So I basically copy-pasted it in, because I had nothing, and then fixed it from there.}{P6}

P14 came into the course without an electronics background and called their rule the ``circle of confidence''. Where they knew the subject, they refused the AI's answer until an outside source agreed with it, \pq{Don't trust it. Need citation like YouTube or Reddit. Check the information}{P14}. In areas they did not know, they took the answer, \pq{Trust it a lot in areas of non-competence}{P14}. Code sat in a third position, accepted on the way in and broken afterwards, \pq{Trust the code though. Break it afterward}{P14}. The rule gives the AI the most room where P14 was least able to check the answer, in the electronics they had not studied. P14 described the job as supervision of something unreliable:

\pquote{You act as a guide for the stupid bot that is wrong half the time, but when it's right it's really useful.}{P14}

\paragraph{Students limited how far the tool reached into their work.} Several students chose their tool by how much of the work it could change. P6 kept the AI outside the editor so that they copied in every change themselves:

\pquote{Oh, I use the web chat interface, because I didn't like that it was making direct changes to my stuff. For me, the co-pilot does too much, so I didn't want it to do that, so then I just ask questions. And then if I liked the changes, I copied and pasted them in.}{P6}

P7 picked the AI they considered weaker so that it could not finish the work without them, \pq{I will be able to, like, code with ChatGPT, not code by ChatGPT}{P7}. P12 drew the boundary differently. They wrote most of a smart refrigerator project's code with the AI inside Antigravity, an integrated development environment (IDE), and treated the interface as what decided authorship:

\pquote{If you use a ChatGPT, I always feel like everything is generated by the AI, it's not by myself. But after I use the Antigravity, I'll use the AI IDE to help me to finish the work, I just think, oh, I would collaborate with the AI assistant.}{P12}

A chat window returns a whole block of code, while an editor proposes changes line by line, so the student can step in between them, \pq{I can do some edits at the same time within here, and I can ask some questions here}{P12}.

\paragraph{Students built in modules and set points at which to stop.} Students structured their code so that one bad piece of generated code could not break the rest, and described the structure as a rule for their own conduct, \pq{Make the project modular --- it will be more successful. Different scripts, not a massively blob of code\ldots{} Don't do spaghetti code.}{P14} P10 applied the same rule to hardware. They got LEDs flashing before adding a distance sensor and checked each part \pq{before it, like, piles up of the problem}{P10}.

Students also set themselves stopping points: once errors piled up, the student dropped the tool and worked by hand. P6 deleted most of what the model had generated for one routine because \pq{the more we tried to vibe code to fix it, the more we didn't really understand what was going on}{P6}. Sometimes it was the idea that was dropped rather than the tool. After prompting and modifying at length without much change in the results, P12 would \pq{give up with this idea and come up with a new idea by myself}{P12}.

\paragraph{Students guarded the idea by learning with the tool or keeping it out.}\label{sec:AItodeepen}
Learning with the tool puts the student's own understanding before the AI's answer. P4 pasted generated code back into the AI and asked it to explain, \pq{I have to know the code so that I can revise it}{P4}. P6 asked about a component the class had not yet covered without requesting a change, \pq{that was mostly just asking, like, where should we look? How do we make the servo move this many degrees? But it wasn't like a design change}{P6}. Asked at what point a project became their own, P18 gave two conditions:

\pquote{one is if it's as close to what I\ldots{} to my vision as possible. The second thing is\ldots{} what I learned from it, and if I'm able to replicate enough.}{P18}

Other students asked the AI for the typical answer in order to move away from it, using the average of the field as a marker of where not to go. P18 explained the reasoning, \pq{It's useful for helping you figure out what you need to make something, but I don't think it's entirely useful for just replacing critical thinking}{P18}. P11 asked for a novel concept and wrote their own instead:

\pquote{what's a unique way of measuring time?\ldots{} it didn't give me anything I liked. I don't remember what it gave me, but, like, I ended up just writing out my own.}{P11}

A generated diagram or explanation can also be a way into code the student has to own, and P5 described the order of work:

\pquote{that's why I make these plant UML diagrams at first, because I'm like, oh, okay, I can have a broader view of what's happening, You know? And then, once I have the broader view, I can, like, go back in and see if there's any, like\ldots{} I can, like, do a cursory review of the code.}{P5}

Planning before generating keeps the plan the student's and leaves the AI to fill it in. P6 had generated a whole system on an internship and scrapped it, and from then on would \pq{come up with a high-level plan, and then fill in the details --- not generating everything and then trying to figure out what's happening}{P6}. P12 worked one step at a time, \pq{You need to start by step, like, first you need to connect with this sensor together, and then take a picture, and send it to ChatGPT, you know. And, and ask for chatty, oh, what should I do for the next step?}{P12}. P16 used the AI to get oriented in an unfamiliar field and then stopped, \pq{once you start getting, like, all this information in your own context, then I kind of, like, free away from it}{P16}.

\label{sec:rejecting}
At the far end some students kept the tool out of ideation on principle, and the rule depended on whether the student had an idea they wanted to protect, as P2 put it above. P4 kept the AI out of concept generation and used it to check a concept the team already had, \pq{my team and I came up with the idea, but we definitely asked ChatGPT to see if our idea is capable or not}{P4}. P16 kept the concept and delegated the rest:

\pquote{write the abstract on your own, and then let AI handle, like, the really intricate stuff, like, just provide the data, that's it\ldots{} but unless you don't have an abstract. It's just gonna make stuff up.}{P16}

P18 kept a feature that already ran on their own computer against the AI's advice to drop it, \pq{that's not at all what I want to do, and that feels too simple}{P18}.

\subsection{Finding 5: External Influences Push AI Use Toward Design Intent Erosion}
\label{sec:influences}

Several influences from outside the students pushed them to use AI in ways that led to \emph{design intent erosion}. We found four. The first is the tool itself, which sets direction through \emph{AI hyperaffording design direction} (Section~\ref{sec:hyperafford}). We describe the other three here, and Section~\ref{sec:pushback} discusses which practices push back on which influence.

\paragraph{Course permission and time.} The course permitted generative AI and included AI instruction files in its template, and it rewards finished work on a two-week rhythm. By our coding, thirteen of eighteen participants said they could do the work without the tool but not in the time the course allows, \pq{Yeah, I think I can do it, but it will, like, take me more time}{P10}. Fifteen said their delegation grew when a task felt low in stakes, \pq{this is not something that will, like, determine the grading or, like, change the grading criteria, so it's not so important thing, so we just let it go. Or, we just, like, let AI to help us to fill in th\ldots{}}{P10}. P8 gave the workload as the reason students lean on the tool, \pq{It's because of some class requirements, and we are very busy. Like, the class itself is too\ldots{} it's too overload. I mean, we really do not have that much time}{P8}.

\paragraph{Grades and classmates.} Students measured their work against their classmates'. P10's team prompted the AI for a poster on the spot because \pq{everyone else get a poster in this room}{P10}, and P12 found the team's idea \pq{not very fancy, actually, compared with other groups}{P12}. Grades reward visible effort, and \emph{design intent cosmetics} responds to that. P15's team generated its prototype images and then redrew them by hand, and, asked whether the redrawing was mostly to show effort, P15 said \pq{this class, like, obviously in the beginning was very, like, hands-on, like, we got to draw out the storyboards, and, like, a lot of our stuff was on paper, so we were like, okay, like, if we're AI generating this, might as well also draw it out just to\ldots{}}{P15}. P10's team put the story of the project, its lessons and its experience with users into the documentation because \pq{Professor wants to see more of our efforts we put in this project}{P10}, so that \pq{graders can see those efforts}{P10}.

\paragraph{The norm of unacknowledged use.} The interviews and our own observation as the teaching team show a norm of heavy use that goes unmentioned. For P11, both sides of an assignment know of the use and neither mentions it, \pq{I know my teachers expect that I'm going to use AI\ldots{} both of us are gonna know we both used AI, even though we're not telling each other}{P11}. P18 described classmates who \pq{were using AI quite heavily. A lot of people, for sure, yeah}{P18} while giving it no credit, and called that \pq{a bit dishonest}{P18}. Under that norm, keeping flawed output and removing the tool's marks stop looking like shortcuts. Seven participants kept a generated artifact they knew was wrong because it still did its job, and the sketch in Figure~\ref{fig:handins}a.1 is one such artifact.

\section{Discussion}
\label{sec:discussion}

When did design intent survive (RQ1)? Among these eighteen students, design intent survived when students arrived with a conviction firm enough to state, and then did the work to steer their idea through the AI. Where that conviction was missing, the direction the tool afforded most readily became the intention by default. Students still played a role in refining the design the AI set, and ended with a better specified version of the AI's design.

A firmly held conviction might look like design fixation, but the two differ in what is held and how. Fixation is attachment to particular features or solutions, often taken from an example, and it narrows the alternatives a designer considers without their noticing~\cite{jansson1991fixation}. The students whose intent survived held to a goal they could state and justify, and they steered the AI to explore the design space toward the goal rather than keeping what the AI first produced.

How did students reassert design intent (RQ2)? They used the AI more selectively, for more targeted tasks, and to widen the design alternatives. Others reasserted it only through cosmetic changes.

How well could students explain the design decisions in their submissions (RQ3)? Several could not, because the artifacts through which a rationale becomes inspectable had been skipped, generated, or made in retrospect. Specifying and checking are the core skills that AI work now demands (Section~\ref{sec:steering}).

\subsection{Students struggle between cosmetic and real responses to assert intent}
\label{sec:postures}

It would be easy to classify the shallow cosmetic remedies and the deep strategies for asserting intent as things that bad students and good students do, respectively, but we saw the same students do both. It is clear the students are struggling to figure out their role in the human-AI collaboration. 

We reserve judgement on these students. Adopting AI can feel to them like a precondition for employment in a precarious time, and in this class they were permitted to use it, so they did not need to cover their tracks to avoid being caught. Nevertheless, there were signs of shame about the AI use throughout the interviews, which we believe comes from students' own reflections on whether what they did was best for themselves and their designs. Students had noticeable uncertainty about what they did and why they did it; they wanted to claim agency over the AI, but were not secure that they had done so successfully. From this perspective, the erosion of the design record is more concerning, because it impedes the student's ability to reflect on what worked well and what did not in their own design work. %

P15's team redrew the model's interaction diagram one to one to show effort (Section~\ref{sec:cosmetics}), and asked whether the redraw also helped the team check the diagram, P15 again mentioned effort. In another lab the team replaced the model's sketches with a drawing of its own hardware because \pq{it was, like, more accurate}{P15}, which is repair (Section~\ref{sec:repair}). P11 scrubbed the stylistic markers out of generated text and also refused the AI's first answers and wrote their own concept, since they would \pq{typically never take its first answer unless it's amazing}{P11}. P11 did the scrub during the same line-by-line read of the team's README in which they made sure that \pq{purposely ingrained design decisions}{P11}, such as a caching layer the AI added only when told to, were called out. One of P5's generated diagrams also received both kinds of work: a request to flatten it, quoted below, and the removal of a wrong power connection (Section~\ref{sec:repair}).

Practice could also change within one task. P16 let generated code stand without understanding it (\pq{I just accept it}{P16}) until it was either failing or working, \pq{then I'm like, okay, now it's time to, like, dig in}{P16}. P16 then skimmed the code until they could explain it and \pq{teach somebody else about what my code does}{P16}. What decides the practice is the task and the moment, so a category such as the AI-dependent or the AI-resistant student would mis-describe every participant we interviewed.

\begin{figure*}[t]
\centering
\resizebox{\textwidth}{!}{%
\begin{tikzpicture}[x=1cm,y=1cm,
  pbox/.style={draw, text width=2.9cm, minimum height=2.7cm, align=flush left,
               inner sep=7pt, font=\footnotesize}]
  \draw (0.3,0.55) -- (6.95,0.55);
  \node[font=\scriptsize\scshape, fill=white, inner sep=2pt] at (3.5,0.55)
    {\emph{design intent cosmetics}: working the surface of a design the AI determined};
  \draw (7.05,0.55) -- (17.45,0.55);
  \node[font=\scriptsize\scshape, fill=white, inner sep=2pt] at (12.25,0.55)
    {\emph{design intent recapture}: gaining intent the AI did not supply};
  \node[pbox, fill=gray!18, anchor=north] at (1.75,0) {\textbf{Accept slop}\\[3pt]
    The flaw in the output is found and allowed to stand because the artifact still does its
    job.};
  \node[pbox, fill=gray!12, anchor=north] at (5.25,0) {\textbf{Polish the AI's design}\\[3pt]
    The output is refused and corrected, but the design being corrected is the AI's.};
  \node[pbox, fill=gray!6, anchor=north] at (8.75,0) {\textbf{Polish one's own design with the tool}\\[3pt]
    The student sets direction and structure, then delegates wording, syntax and finish.};
  \node[pbox, anchor=north] at (12.25,0) {\textbf{Learn with the tool first}\\[3pt]
    The exchange leaves an intent, an alternative or an explanation the student did not have
    before.};
  \node[pbox, anchor=north] at (15.75,0) {\textbf{Keep the tool out}\\[3pt]
    The parts of the work the student counts as their own are kept away from the tool.};
  \draw[dashed] (7.0,0.8) -- (7.0,-2.95);
  \node[font=\scriptsize, fill=white, inner sep=1.5pt] at (7.0,-2.7)
    {$\leftrightarrow$ iterative AI refinement};
  \draw[->, thick] (0.3,-3.25) -- (17.45,-3.25);
  \node[font=\footnotesize\itshape, anchor=west] at (0.3,-3.55) {less of the design intent kept by the student};
  \node[font=\footnotesize\itshape, anchor=east] at (17.45,-3.55) {more of the design intent kept by the student};
  \node[draw, fill=gray!8, minimum width=17.15cm, minimum height=0.62cm,
        font=\scriptsize, anchor=north] at (8.875,-3.75)
    {Curatorial stance toward AI: judging what the model may touch and what survives, at every
     posture. Reported in Finding~4.};
\end{tikzpicture}}
\caption{Students took five postures toward the tool, ordered here by how much of the design intent the student keeps (Section~\ref{sec:postures} relates them to Table~\ref{tab:taxonomy}). The dashed line separates \emph{design intent cosmetics} (left) from \emph{design intent recapture} (right), and iterative AI refinement falls on either side, depending on who sets the acceptance criteria. The bar marks the curatorial stance, shown at every posture.}
\Description{Five labelled boxes in a row along an arrow that runs from less of the design intent kept by the student on the left to more on the right, with a dashed line dividing \emph{design intent cosmetics} from \emph{design intent recapture} and a wide bar for curating underneath. From left to right the boxes are accept slop, polish the AI's design, polish one's own design with the tool, learn with the tool first, and keep the tool out. The first two sit under the \emph{design intent cosmetics} label and the last three under the \emph{design intent recapture} label. The dashed line between them is marked iterative AI refinement. Cosmetics work the surface of a design the model determined; \emph{design intent recapture} gains an intent from the designer. The same student took more than one posture, and four of the five postures recur across most of the cohort.}
\label{fig:postures}
\end{figure*}
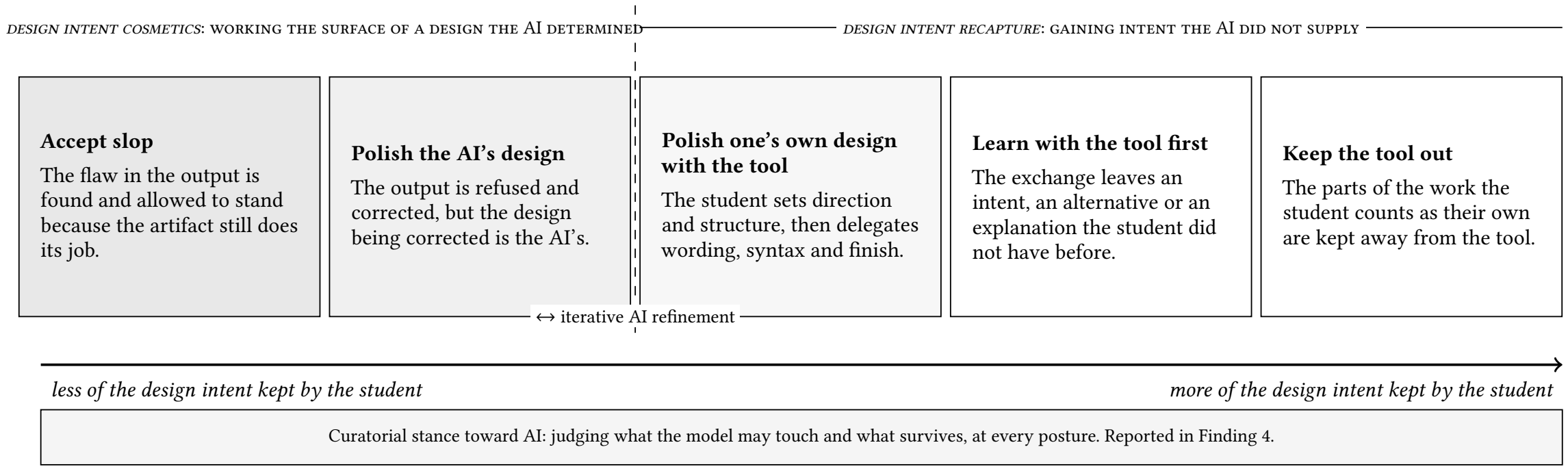

\subsection{Pushing Back Against the External Influences}
\label{sec:pushback}

The recapture practices of Section~\ref{sec:recapture} push back on three of the four influences of Section~\ref{sec:influences}. Students who kept the AI away from their idea pushed back against the course's permission to use it at every step. Students who set rules for the tool, or learned with it before deciding, pushed back against the tool's pull toward the directions it makes easy. Students who set rules for themselves pushed back against the norm of using AI without saying so. %

Students cannot set the norm for good and bad AI use in design work on their own. That norm has to come from informed course policy, which is not yet established or well researched in HCI: we are missing rules for good AI co-design, as well as a commitment of the kind a professional code of conduct for AI use gives. The need is pressing because we find that erosion is hidden from graders and often from the students themselves, and can be identified only through in-depth artifact walk-throughs, which are impractical for grading or for a quick assessment of design quality.
We can read the erosion and the two kinds of reassertion together through the four forces of \citet{lessig2006code} (Section~\ref{sec:related-agency}). Course permission can be understood as \textit{the law} here, grades and comparison with classmates are \textit{the market}, unacknowledged use is \textit{the norm}, and the tool is \textit{the architecture}.

\subsection{Design Documentation Artifacts No Longer Reflect the Process}
\label{sec:grading}

We conclude that \emph{while AI cannot (yet) do deep meaningful design work, with AI it becomes harder to see what design work has meaning.} We write this as members of the teaching team as much as researchers. The course grades the second half of each lab and the final project from what students hand in, the sketches, storyboards, interaction diagrams, write-ups, and demonstration videos. The understanding behind this grading strategy is that design is the process and that these process artifacts are where the design process can be assessed. Design quality itself is too subjective to grade directly, so graders read signifiers of rigorous design work instead: completeness of exploration, a clean write-up, a sketch that comes before the build. In this course offering, the artifacts looked finished and complete for nearly every team, and the interviews showed how little that finish told us.

On the other hand, there was good design work behind artifacts that on first inspection looked generated. P5's diagrams were P5's way into the code, yet they looked like any generated diagram, and so did P2's polished AI poster. Work with no design behind it looked just as good. P15's team kept sketches it had only glanced at, and P11's first sketch was made after the device. We could tell these apart only in conversation, with the repository and the chat logs open, and often not even then. A grader who reads only the artifacts sees only these surface-level signifiers.

A counterpart to our concern about the influence of AI on design intent and the design process is course performance. Students had more working projects, and grades across the course were higher, usually because fewer projects were incomplete due to technical difficulties. At the final presentations, the teaching team had expected the amount of generated material to weaken the projects and was surprised by how strong they were. Having working projects meant that students could more quickly engage with testing and refining designs with users. In future iterations of this class, we will put more emphasis on this latter process.

Design education has more than one account of what a project course in interactive device design is meant to build. One tradition asks the designer to work in conversation with their materials, so that the work ``talks back'' and the designer learns a medium by handling it~\cite{schon1992designing, fallman2003design}. On that account, learning to work with a new AI tool is part of learning to design. A second tradition, in human-centered computing curricula, adds early, low-cost prototyping, so that an interaction can be tried with users before it is built~\cite{hewett1992curricula}. A third tradition treats design as a culture of intention, where the designer commits to bringing about what they value rather than resolving what they are handed~\cite{nelson2012designway, nelson2000case}. Our findings bear on all three.

Good design requires a good process, and the process now has to be reaffirmed by the course rather than assumed from the hand-in. That means asking for intentional design at the pace the work needs, and \textit{reflection on how the AI co-design process shapes the making of design intent}. Sometimes that pace is fast, where a generated draft is the right way to test an idea. Often it is still slow, where a deliberate decision has to be made before anything is generated. It also means teaching how much a strong design intention, and the conviction to hold it, decide what a student gets from the tool, since the recapture practices of Section~\ref{sec:recapture} presuppose one.

\subsection{Potential Remedies for Design Intent Erosion}

The usual response to polished generated output is to ask for human sketches, iterations and human-written reflection. In these projects, the record was distorted, left incomplete, generated or reordered. A rubric that reads process now reads what the AI wrote, or what a student drew to satisfy it. In the current year's offering of the course, we state more explicitly when to use AI and when not to, and also provide agent instructions. Thirty percent of each lab's rubric now asks for work without AI: initial conceptual sketches and notes, documentation of how the idea developed, and reflection on materials, at 10\% each. We told students that AI is ruled out for this part of the rubric because of what we found with earlier students. Physical presence in the lab is required to inspire accountability, since students are more likely to do the actual design work when we all watch each other work. The recommendations below aim to make \emph{design intent recapture} visible so that it can be recognized and encouraged.

\emph{Record the intent before using AI.} Before students use AI on a project's direction, they could commit a short statement of what they want to make and why, with notes or sketches, to the repository. The commit date shows that the intent came first. It also exposes the reversed order of Figure~\ref{fig:teaser}a, since a first sketch committed after the device cannot be the design that produced it. Drafts that students generate to test an idea do not need this checkpoint, and they can be compared against the recorded intent. P18 proposed such a checkpoint before we did.

\pquote{The first checkpoint would be, hey, you're not allowed to use an LLM, you're not even allowed to use Google. Instead. this is the assignment, think about how you need to do it, what do you know? What do you not know?}{P18}

\emph{Treat limits and stopping points as skills.} Students already set limits on the tool (Section~\ref{sec:steering}). A student who can say before starting what would make them stop, and show afterwards where they stopped, has shown design intent in a form that survives the loss of the process record.

\emph{Document dead ends.} We find that a lot of hidden design labour went unacknowledged. Students who carefully thought through, reviewed, and polished the AI's output often appear to ``have done'' less, because the hand-in shows only what they kept (Section~\ref{sec:grading}). Classes also need to account for the volume of bad directions that students consciously rejected, such as the AI ideas P12 set aside or the three rounds in which P16's team worked against the AI's fixation on one idea (Sections~\ref{sec:erosion} and~\ref{sec:record}). A short record of what was rejected, and why, would make this work visible. This tastemaking will be a core skill with the increase of AI design output.

\subsection{Limitations}
\label{sec:limitations}
We cannot make claims to generalizability with this work; we studied one course at one institution, and our participants are students; professional designers might engage with AI differently. However, the course features open-ended labs and projects and permits students to use AI tools, which helps us understand how AI is being adopted and how that is changing design and design instruction. We report counts only within this cohort. The interviews are retrospective self-report. The origin cases are evidence of \emph{provenance loss}, which we keep apart from \emph{erosion of design intent} (Section~\ref{sec:record}). Participants were describing their work to people who had graded it. While we have grounded this work in analysis of design artifacts and student reflections, there is still a great deal of subjectivity. Automated coders supplied the instances. Because they can converge on a reading a human analyst would reject, the constructs come from a separate human pass (Section~\ref{sec:method}). While this is the latest in a series of papers about how AI use is evolving, students, course conditions and tools are all changing. Other theories and explanations link to this work, but we find them challenging to discuss fully in one paper and hope they motivate future work.
\section{Conclusion}
\label{sec:conclusion}
In this paper, we describe how the artifacts that design education reads as evidence of design work no longer show whether the design work behind them was carried out with intentionality (Section~\ref{sec:grading}). Design intent survived where a student brought a conviction firm enough to state and then steered the tool toward it; it eroded where the tool sat between every step or set the direction on its own. Students reasserted design intent in two ways that can look alike. The reverse also holds: work that looks generated can carry a firm intention. \emph{Design intent cosmetics} restores only the feeling of authorship. \emph{Design intent recapture}, by repair, steering, or guarding the idea, leaves the design with a firm intention of the student. Educators should assess steering and a record of intent that predates generation, since final hand-in alone now shows signifiers of design we may no longer rely on. Course policy has to say what good and bad use of the tool is, because no individual student can set that norm. Toolmakers should make provenance travel with a workflow across sessions, so that an assistant's memory that can influence a design can show what it brought back from earlier work.
 
\begin{acks}
We thank the students of the Fall 2025 offering of Interactive Device Design. They did amazing work in the course, as their final presentations clearly showed. We especially thank the eighteen who walked us through their projects. They spoke openly about how they had used AI, even where talking about the AI's share in their work was uncomfortable, and they shared their repositories, chat logs, sketches and other artifacts with us.
\end{acks}

\section*{Use of AI Tools}
The authors used generative AI tools (Claude) to improve language and readability in parts of the manuscript, find or summarize papers on a specific topic, code the interview transcripts under the researchers' adjudication as described in Section~\ref{sec:method}, draft or rewrite text in some parts of the manuscript and generate or revise several figures or tables. All outputs were reviewed and verified by the authors. The findings, claims, evidence and intellectual contribution are the authors' own, as the ACM authorship policy requires~\cite{ACM-Publications-Board2023-wp}.

\bibliographystyle{ACM-Reference-Format}
\bibliography{GenAI-prototyping-class,manual-references,related_additions}

\clearpage
\appendix

\section{Interview and Analysis Details}
\label{app:method}

\paragraph{The coding pass.} The division of labour in the coding pass described in method was as follows. Before coding began, the first author chose \citeauthor{pugh2020autonomy}'s account of autonomy as the interpretative lens and gave it to the coders, together with the research questions, as part of their instructions. The coders read transcripts from which participant names had been removed. The coders were Claude Sonnet 4.6 models, run through Claude Code. For each interview, three model coders worked independently, applying existing codes and proposing new ones, and a fourth model compared their outputs and listed where they agreed and where they differed. At a checkpoint after each interview or small batch of interviews, the first author decided for every proposal whether to adopt it, merge it with an existing code, redefine it, or hold it back. The code system changed only through these decisions, made over about three weeks between late March and mid-April 2026.

\paragraph{Check of the participant counts.} The participant counts we report rest on the codes the AI coders assigned to passages. Two authors checked these assignments against the transcripts for a stratified sample of 61 of the 183 participant--code pairs behind the printed counts, each without seeing the other's ratings. One was the first author, and the other had not taken part in the coding. The first author found 58 of the 61 assignments supported by the passage and the other author 59, and the two agreed on 58 pairs (95\%). They discussed the three pairs on which they differed and agreed that all three were supported. Both had rejected the remaining pair, a passage about which chatbot subscription a student paid for that had been coded as an integration boundary. We removed that participant, so the count for integration boundaries falls from 8 to 7. The supplementary material gives the codebook, example excerpts for each printed count, and the 61 checked pairs with both readers' judgements. The counts give direction and context. A different inductive setup or coding process would have produced slightly different numbers.

\paragraph{Anonymisation.} We publish no repository links and describe projects by what they do and withhold their titles, because several titles are distinctive enough to identify a student.

\paragraph{Editing of quotes.} We removed fillers such as ``like'' and ``you know'', false starts and repeated words, corrected the transcript's spelling of names such as Verplank, marked omissions with an ellipsis, and put words we substituted in square brackets. Quotes from interviews documented by notes keep the wording of the notes.

\clearpage
\section{Taxonomy and Participants}
\label{app:tables}

\begin{table*}[!h]
\caption{The taxonomy of design intent reassertion. The two kinds differ in what the work leaves behind, and the test between them is whether the student can afterwards state an intent the AI did not supply, name an alternative they set aside, or explain why a decision went the way it did. For three cases, Section~\ref{sec:recapture} also reports what preceded the decision. The three forms of recapture differ in what they act on. Numbers are participants, of eighteen, who showed the practice at least once.}
\Description{A two-level table. The first kind, design intent cosmetics, has four forms that act on the signifier, the record, or nothing: redrawing the AI's design by hand, adding early sketches after the build, removing the tool's marks, and keeping the flaw. The second kind, design intent recapture, has three forms: repair, which acts on the artifact; steering, which acts on the process through rules for the tool and rules for oneself; and guarding the idea, by learning with the tool first or keeping it out. Each row lists the coded practices with participant counts and the section that reports them.}
\label{tab:taxonomy}
\small
\begin{tabular}{@{}>{\raggedright\arraybackslash}p{0.17\textwidth}>{\raggedright\arraybackslash}p{0.17\textwidth}>{\raggedright\arraybackslash}p{0.10\textwidth}>{\raggedright\arraybackslash}p{0.41\textwidth}>{\raggedright\arraybackslash}p{0.06\textwidth}@{}}
\toprule
Kind & Form & Acts on & Practices, and participants of 18 & Where \\
\midrule
\multirow{4}{=}{\emph{Design intent cosmetics}: restores the feeling of authorship and leaves the design as it was}
 & Redrawing the AI's design by hand & the signifier & the diagram redrawn one to one (P15's team, Figure~\ref{fig:teaser}b) & \S\ref{sec:cosmetics} \\
 & Adding early sketches after the build & the record & a sketch generated after the device (P11, Figure~\ref{fig:teaser}a); hand-drawn ideation filed as the start after the device worked (P7, Figure~\ref{fig:p7story}) & \S\ref{sec:cosmetics} \\
 & Removing the tool's marks & the record & style markers scrubbed from generated text (P11); chat logs deleted (3) & \S\ref{sec:cosmetics} \\
 & Keeping the flaw & nothing & generated output kept although known to be wrong (7); reprompting without a theory of what will change the AI's output (P8) & \S\ref{sec:cosmetics} \\
\midrule
\multirow{5}{=}{\emph{Design intent recapture}: leaves the student with an intent, an alternative, or an explanation the AI did not supply}
 & Repair & the artifact & redoing, restitching, and reworking generated artifacts (Figure~\ref{fig:handins}); a wrong power connection removed (P5); a wrong hardware version caught (P17) & \S\ref{sec:repair} \\
 & Steering, rules for the tool & the way of working & directive prompting (17); grounded prompting (15); curatorial stance (17); delegated verification (3) & \S\ref{sec:steering} \\
 & Steering, rules for oneself & the student's conduct & trust calibrated by domain (10); integration boundaries (7); modular structure (4); stopping once errors pile up (6) & \S\ref{sec:steering} \\
 & Guarding the idea, by learning with the tool first & the idea & AI as teacher (11); planning scaffold first (9); the AI's defaults as a marker of where not to go (6); diagrams as a way into code (4) & \S\ref{sec:AItodeepen} \\
 & Guarding the idea, by keeping the tool out of it & the idea & idea strength decides (15); principled rejection of AI ideation (13) & \S\ref{sec:AItodeepen} \\
\bottomrule
\end{tabular}
\end{table*}
\begin{table*}[!h]

\caption{The eighteen participants, their final projects and their pre-class background. \emph{Team} gives the final-project team size, with teammates who were also interviewed named by ID. \emph{Design} and \emph{Tech} give the longest experience a student reported across the skill items of the pre-class survey, in the survey's own bands from tried it to five or more years. \emph{AI before} and \emph{AI in class} give how often the student used AI design tools before and during the course, from monthly to constant, the survey's top band.}
\Description{A table of the eighteen participants, listing final project, team size, design and technical skill ratings, and how often each used AI before and during the class. The design items were UI, interaction design, and UX research. The technical items were frontend coding, backend coding, electrical prototyping, and physical prototyping. The before-course rating takes the higher of daily life and academic life. Every student already used AI design tools before the class, and ten of the eighteen used them daily or more.}

\small
\begin{tabular}{@{}l>{\raggedright\arraybackslash}p{0.32\textwidth}lcccc@{}}
\toprule
ID & Final project & Team & Design & Tech & AI before & AI in class \\
\midrule
P1  & Tangible cardboard interface for thinking through objects & 2 & 2 years & 4 years & daily & daily \\
P2  & Interactive music lamp & 2 & 2 years & tried it & weekly & daily \\
P3  & Skyline light-and-sound installation & 3 & 2 years & 3 years & daily & daily \\
P4  & Camera-based gesture DJ & 3 & 2 years & 4 years & constant & weekly \\
P5  & Sentiment-sensing drink mixology device & 3 & 4 years & 3 years & daily & weekly \\
P6  & Cooking rhythm game & 4 & a year & 4 years & weekly & weekly \\
P7  & Comfort plushie with touch sensing & 2 (with P9) & months & a year & weekly & weekly \\
P8  & Star-pattern fortune wearable & 3 & a year & tried it & daily & daily \\
P9  & Comfort plushie with touch sensing & 2 (with P7) & a year & 3 years & monthly & weekly \\
P10 & Decision lucky-draw box & 3 (with P13) & 4 years & 4 years & daily & daily \\
P11 & Train-departure alarm clock & 2 & 2 years & 3 years & weekly & monthly \\
P12 & Smart fridge assistant & 3 & 4 years & a year & monthly & constant \\
P13 & Decision lucky-draw box & 3 (with P10) & 2 years & a year & daily & daily \\
P14 & Direction-pointing friend-finder watch & solo & 3 years & 5+ years & constant & constant \\
P15 & Sign-language voice-assistant device & 4 (with P16) & 4 years & months & daily & daily \\
P16 & Sign-language voice-assistant device & 4 (with P15) & months & a year & daily & weekly \\
P17 & Interactive transit map of a station line & solo & tried it & 2 years & monthly & monthly \\
P18 & Brain-interface-controlled robot arm & 3 & a year & 4 years & monthly & monthly \\
\bottomrule
\end{tabular}
\label{tab:participants}
\end{table*}

\end{document}